\documentclass[11pt,a4paper]{article}
\ifdefined\GWPreview
\usepackage[margin=2.5cm]{geometry}
\else
\usepackage{jheppub}
\fi

\usepackage[T2A,T1]{fontenc}
\usepackage[utf8]{inputenc}
\usepackage{amsmath,amssymb,mathtools,physics}

\DeclareMathAlphabet{\matheucal}{U}{eus}{m}{n}
\DeclareMathAlphabet{\mathpzc}{OT1}{pzc}{m}{it}

\usepackage{graphicx}
\usepackage{placeins}
\usepackage{booktabs}
\usepackage{xcolor}
\ifdefined\GWPreview
\usepackage{cite}
\usepackage[
    colorlinks=true,
    linkcolor=blue!50!black,
    citecolor=blue!50!black,
    urlcolor=blue!50!black
]{hyperref}
\fi

\graphicspath{{figures/}}

\newcommand{\Uexp}{\mathpzc{U}}
\newcommand{\Wexp}{\mathpzc{W}}
\newcommand{\rhosq}{\widetilde{\rho}}
\newcommand{\rhosqprime}{\rhosq^{\mkern2mu\prime}}

\newcommand{\Rosc}{\mathcal{R}}
\DeclareFontFamily{U}{bboldscaled}{}
\DeclareFontShape{U}{bboldscaled}{m}{n}{<-> s*[1.155] bbold10}{}
\DeclareMathAlphabet{\mathbbold}{U}{bboldscaled}{m}{n}
\newcommand{\one}{\mathbbold{1}}

\usepackage{etoolbox}
\makeatletter
\patchcmd{\l@section}{1.0em \@plus\p@}{0.75em \@plus\p@}{}{\PackageError{GW}{TOC spacing patch failed}{Check the class definition.}}
\let\GWOriginalContents\tableofcontents
\renewcommand{\tableofcontents}{\begingroup\small\setlength{\baselineskip}{11.5pt}\GWOriginalContents\endgroup}
\makeatother
\numberwithin{equation}{section}

\title{Noncommutative curvature and phase structure: an exactly solvable quartic matrix model}
\ifdefined\GWPreview
\author{Dragan Prekrat$^{a}$ and Juraj Tekel$^{b}$\\[2ex]
\normalsize\itshape $^a$University of Belgrade -- Faculty of Pharmacy, Department of Physics and Mathematics,\\
\normalsize\itshape Vojvode Stepe 450, Belgrade, Serbia\\[1ex]
\normalsize\itshape $^b$Department of Theoretical Physics, Faculty of Mathematics, Physics and Informatics,\\
\normalsize\itshape Comenius University in Bratislava, Mlynsk\'a dolina, 842 48 Bratislava, Slovakia\\[1ex]
\normalsize E-mail: \href{mailto:dragan.prekrat@pharmacy.bg.ac.rs}{dragan.prekrat@pharmacy.bg.ac.rs},
\href{mailto:juraj.tekel@fmph.uniba.sk}{juraj.tekel@fmph.uniba.sk}}
\date{Draft, 21 December 2026}

\else
\author[a]{Dragan Prekrat}
\author[b]{Juraj Tekel}
\affiliation[a]{University of Belgrade -- Faculty of Pharmacy, Department of Physics and Mathematics, Vojvode Stepe 450, Belgrade, Serbia}
\affiliation[b]{Department of Theoretical Physics, Faculty of Mathematics, Physics and Informatics, Comenius University in Bratislava, Mlynsk\'a dolina, 842 48 Bratislava, Slovakia}
\emailAdd{dragan.prekrat@pharmacy.bg.ac.rs}
\emailAdd{juraj.tekel@fmph.uniba.sk}
\fi
\newcommand{\GWAbstract}{
We isolate the effect of noncommutative curvature on the phase structure of the Grosse--Wulkenhaar model. Omitting the kinetic term gives a quartic Kontsevich model with the equidistant curvature spectrum of the truncated Heisenberg algebra. The angular integral then factorises at finite matrix size, and in the planar limit the squared eigenvalues form a Chern--Simons-type gas with a hard wall. For positive quartic coupling, including indefinite and negative-definite external matrices, the equilibrium is unique and symmetric; both phases and the planar free energy are given in closed form up to one elementary endpoint equation. The one-cut/two-cut boundary is an elementary function of the couplings, with a third-order transition all along its length. As the quartic coupling vanishes, the boundary ends at the upper edge of the curvature spectrum, at the mass scale suggested for the triple point of the full model. The continued negative-quartic saddle instead ends on a line with the planar exponents of pure two-dimensional gravity, which approaches the lower edge. The separation of the endpoints thus measures the width, rather than the mean, of the curvature spectrum. In between, a central core and a peripheral condensate produce at most four density maxima, without additional cuts. We also obtain the general solution of the constrained Stieltjes--Wigert saddle at arbitrary positive finite 't~Hooft coupling, together with its minimum-eigenvalue large-deviation rate. The exact line explains why the weak-curvature expansion fails at small quartic coupling, while a conformal resummation of the same series recovers the endpoint within $0.4\%$ at the eighth and higher orders tested, and independent full-matrix Monte Carlo simulations support the planar solution. The results provide a curvature-only benchmark for the relation between phase structure and renormalisation.
}
\ifdefined\GWPreview
\begin{document}
\maketitle
\begin{abstract}\GWAbstract\end{abstract}
\tableofcontents
\else
\abstract{\GWAbstract}
\begin{document}
\maketitle
\fi

\section{Introduction}\label{sec:intro}

How much of the distinctive phase structure of the Grosse--Wulkenhaar model is generated by curvature alone? In particular, can the displacement of the striped-phase boundary be understood independently of the kinetic term? We address these questions in a matrix model where the curvature interaction can be treated exactly.

Noncommutative spaces, with coordinates obeying relations such as $[x^\mu,x^\nu]=i\theta^{\mu\nu}$, arise as a regularisation of quantum field theory
\cite{Snyder1947}, from combining quantum mechanics with classical gravity at the Planck scale
\cite{DFR1995,Hossenfelder2013}, in the low-energy limit of open strings in a background field
\cite{SeibergWitten1999}, and as effective descriptions of electrons in a strong magnetic field
\cite{KarabaliNair2002}; see Refs.~\cite{DouglasNekrasov2001,Szabo2003} for reviews. Fuzzy spaces, such as the fuzzy
sphere or the truncated Heisenberg algebra, are their finite-dimensional versions, in which a field theory becomes a matrix model with a well-defined integral, accessible to random matrix theory and
Monte Carlo simulation \cite{GuhrMuellerGroelingWeidenmueller1998,Tekel2023review}. On the Moyal plane the mixing of ultraviolet and infrared scales \cite{MinwallaVanRaamsdonkSeiberg2000} spoils the renormalisability of
the $\phi^4$ theory, and the phase diagram contains, besides the familiar disordered and uniformly
ordered phases, a striped or matrix phase in which translation invariance is broken \cite{GubserSondhi2001,AmbjornCatterall2002}.

The Grosse--Wulkenhaar (GW) model \cite{GrosseWulkenhaar2003,GrosseWulkenhaar2005} cures the problem by adding to the action a
harmonic-oscillator term. The resulting $\phi^4$ theory is renormalisable to all orders on the noncommutative $\mathbb R^2$
and $\mathbb R^4$, it is covariant under the Langmann--Szabo duality between positions and momenta
\cite{LangmannSzabo2002}, in four dimensions its beta function vanishes to all orders at the self-dual point of this duality
\cite{DGMR2007}, and there it is non-perturbatively solvable \cite{GrosseWulkenhaar2014,PanzerWulkenhaar2020,GrosseHockWulkenhaar}. It is thus the
prime example of a noncommutative quantum field theory that is both non-trivial and under analytic control. The
oscillator term has a geometric interpretation as the curvature of the background noncommutative space
\cite{BuricWohlgenannt2010,Prekrat2025comment}, and it has been argued that the good behaviour of the model is tied to its
phase structure: the curvature term may shift the onset of the striped phase beyond the range of bare masses required for
renormalisation \cite{Prekrat2021,PBT25}.

A natural setting for exploring these questions is the truncated Heisenberg algebra \cite{BuricWohlgenannt2010}. There the coordinates
of the Moyal plane are replaced by $N\times N$ matrices $X,Y$ built from the truncated ladder operators of the harmonic
oscillator, whose commutator is no longer proportional to the identity: the truncated space is curved. The Grosse--Wulkenhaar action then takes the matrix-model form
\begin{equation}\label{eq:SGW}
    S_{\rm GW}=N\tr\big(\Phi \mathcal{K}\Phi-g_r\mathcal R\Phi^2-g_2\Phi^2+g_4\Phi^4\big),
\end{equation}
where $\Phi$ is the Hermitian matrix field and $\tr$ the ordinary trace; $g_2$, $g_4$ and $g_r$ are the quadratic,
quartic and curvature couplings, respectively. The operator $\mathcal{K}$ is the Laplacian built from double commutators with the noncommutative coordinates $X$ and $Y$, while the curvature matrix $\mathcal R$, quadratic in $X$ and $Y$, carries the oscillator term \cite{BuricWohlgenannt2010,PBT25}. $\mathcal R$ is diagonal in the
oscillator basis and its spectrum is equidistant apart from a uniform $O(1/N)$ shift and a single displaced level; the explicit forms of $\mathcal{K}$ and $\mathcal R$ are
given in Section~\ref{sec:model}.

The phase structure of field theories on fuzzy spaces has been studied extensively by numerical simulation, on the fuzzy
sphere \cite{Martin2004,Panero2007,GarciaFloresMartinOConnor2009,Ydri2014,KovacikOConnor2018}, on the noncommutative
plane and torus \cite{AmbjornCatterall2002,BietenholzHofheinzNishimura2004,MejiaDiazBietenholzPanero2014,BietenholzEtAl2015},
on the fuzzy disc \cite{LizziSpisso2012}, on fuzzy onion-like spaces \cite{KovacikTekel2024,HrmoKovacikTekel2026}, and on the truncated
Heisenberg algebra \cite{PrekratTodorovicRankovic2021,Prekrat2021,PrekratThesis2023,Prekrat2023approx,Prekrat2023curved,PBT25}.
Analytic approaches treat the kinetic term perturbatively, which turns the model into a multitrace matrix model
\cite{Steinacker2005,OConnorSamann2007,Polychronakos2013,Tekel2015,SubjakovaTekel2020,SubjakovaTekel2022}. The characteristic phase structure of these
models comprises: a disordered phase with a symmetric one-cut eigenvalue density (S1), the striped phase with a symmetric two-cut
density (S2), and, once the kinetic term is included, a uniformly ordered phase with an asymmetric one-cut density (A1); stable asymmetric phases also arise in phenomenological multitrace models \cite{BukorTekel2025}.
Where all three phases are present, they meet at a triple point. For the Grosse--Wulkenhaar model on the truncated Heisenberg algebra, earlier simulations of the full model \cite{Prekrat2021} motivated the limiting curvature-induced displacement of the triple point to $g_2=16g_r$ discussed in Ref.~\cite{PBT25}.
More broadly, related spectral transitions occur in Dirac ensembles, where the geometry itself is random rather than fixed \cite{BarrettGlaser2016,KhalkhaliPagliaroli2021,DArcangeloGnutzmann2026,BukorEtAl2026}, and positivity-based bootstrap methods give access to critical behaviour in multitrace and multimatrix models \cite{KhalkhaliEtAl2025} and to the eigenvalue distributions of multitrace models \cite{KovacikMagdolenova2025}.

\begin{figure}[!t]
\centering\includegraphics[width=\textwidth]{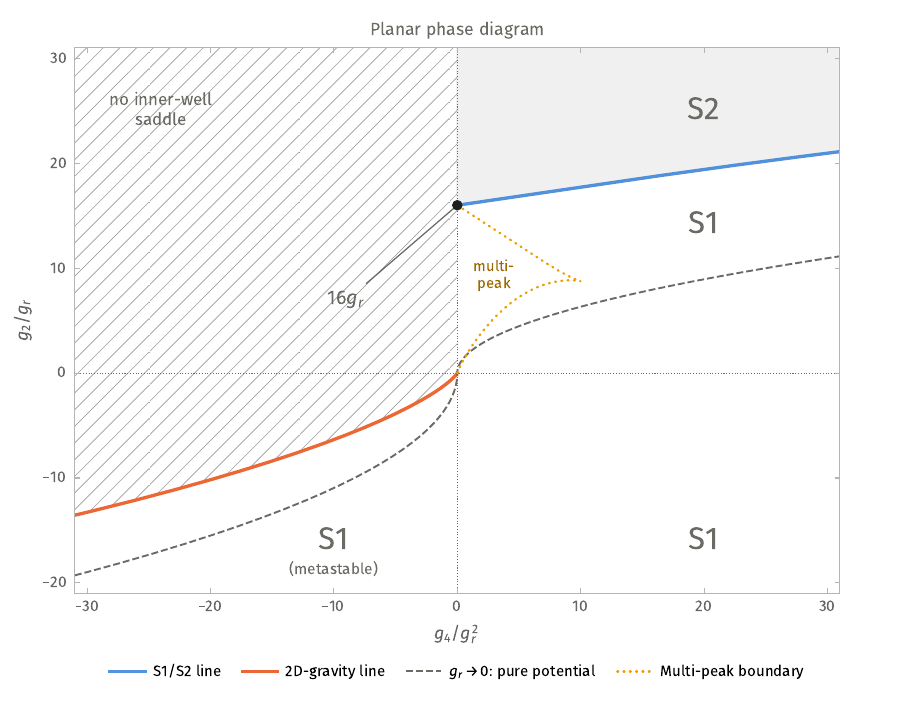}
\caption{Planar phase structure. Blue: equilibrium S1/S2 boundary \eqref{eq:line-intro}, ending at $g_2=16g_r$ (dot). Orange: two-dimensional-gravity line of the metastable S1 saddle at $g_4<0$; dashed grey: the pure-potential transition line $g_2=2\sqrt{g_4}$ and the pure-quartic (BIPZ) gravity line $g_4=-g_2^2/12$ ($g_2<0$) \cite{BIPZ1978}. Hatching: no inner-well saddle. Gold dotted: boundary of the multiple-peak region within S1 (Fig.~\ref{fig:phase}). The two critical lines end at opposite edges of the curvature spectrum, $16g_r$ and $0$.}\label{fig:intro_overview}
\end{figure}

Our starting point is Ref.~\cite{PBT25}, which investigated the model without the kinetic term through an expansion of the effective action in the curvature coupling $g_r$ and hybrid Monte Carlo (HMC) simulations. Several observations remained unexplained. First, the perturbative transition lines fail at small quartic coupling
$g_4$, with turning points that jump from order to order. Second, at small $g_4$ the
eigenvalue distributions develop a central peak as well as peripheral peaks, and at even smaller $g_4$ the histograms exhibit an apparent multicut structure, which raised the question of new phases. Finally, the central density becomes nearly linear in the mass coupling near the transition at small $g_4$.

In this paper we also drop the kinetic term, but we treat the curvature term exactly. Motivated by nonperturbative treatments of background fields~\cite{FranchinoVinasQuevillonSaviot2026}, we retain the full curvature dependence of the angular integral, so that the multitrace expansion is recovered as its weak-curvature expansion. For the equidistant curvature
spectrum
\begin{equation}\label{eq:ladder-intro}
R=-\frac{16}{N}\,\mathrm{diag}(1,2,\dots,N),
\end{equation}
the large-$N$ form of the curvature matrix, the angular integral is of Harish-Chandra--Itzykson--Zuber (HCIZ) type
\cite{HarishChandra1957,ItzyksonZuber1980} whose determinant factorises, and the model becomes a gas of eigenvalues $\lambda_i$ of $\Phi$ with an additional curvature-dependent
pair contribution to the logarithm of the measure,
\begin{equation}\label{eq:pair-intro}
    \log\frac{\sinh[8g_r(\lambda_i^2-\lambda_j^2)]}{8g_r(\lambda_i^2-\lambda_j^2)}\,.
\end{equation}

Without the kinetic term the model is also the quartic analogue of Kontsevich's matrix model \cite{Kontsevich1992} with an equidistant external matrix, solved for positive external matrices by Grosse, Hock and Wulkenhaar
\cite{GrosseHockWulkenhaar,BranahlHockWulkenhaar2020,HockWulkenhaar2021}, and in the complex Langmann--Szabo--Zarembo model Santilli and Tierz related the HCIZ reduction to constrained Stieltjes--Wigert ensembles \cite{SantilliTierz}. In our case, the planar distribution of squared eigenvalues is governed by a Chern--Simons matrix model with a hard wall. For positive quartic coupling, the arithmetic spectrum gives a planar solution for all quadratic couplings, including the indefinite and negative-definite regimes outside the hypotheses of the known solution. The unconstrained Chern--Simons solution~\cite{Marino2004CS} and generic hard-wall third-order transitions~\cite{GrossWitten1980,Wadia1980,MajumdarSchehr2014,CundenFacchiLigaboVivo2019} are known; here the eigenvalue reduction locates the equilibrium support and the S1/S2 boundary explicitly and gives its transition amplitude across the full coupling range. Beyond the quartic case, HCIZ integrals are also used for $\Phi^3$ matrix field theory in
Refs.~\cite{KanomataSako2022,KanomataSako2023}.

A further result concerns the constrained Stieltjes--Wigert saddle of Ref.~\cite{SantilliTierz} (Section~4.5, eq.~(4.17)), analysed there in two limiting regimes. We solve it for every positive finite 't~Hooft coupling and wall position (Section~\ref{sec:sw}), obtaining the equilibrium density, its endpoint and the leading minimum-eigenvalue large-deviation rate of the undeformed ensemble. This makes the present model relevant to constrained Chern--Simons ensembles independently of its field-theoretic origin.

The central result for the phase diagram is the exact S1/S2 boundary,
\begin{equation}\label{eq:line-intro}
g_2^*=16g_r+\frac{g_4}{4g_r}\log\left(1+\sqrt{1-e^{-64g_r^2/g_4}}\right),
\end{equation}
shown with the rest of the planar phase structure in Figure~\ref{fig:intro_overview}. As $g_4\to0^+$ it ends at $g_2^*=16g_r$, the upper edge of the curvature spectrum rather than its mean: curvature does not merely shift the mass, it changes the spectrum of the quadratic form. This gives a nonperturbative derivation of the curvature-only endpoint, previously estimated by extrapolating the transition line and argued for by bounds in Ref.~\cite{PBT25}. The scale coincides with the proposed limiting triple-point mass of the full model, but there is no triple point in the curvature-only equilibrium.

This endpoint is what enters the renormalisation argument, through a comparison of scales: in the conventions of Ref.~\cite{PBT25}, the required bare mass displacement is of order $\log N$ in the unscaled quadratic coupling $G_2=Ng_2$, while a nonzero limiting endpoint produces a displacement of order $Ng_r$, parametrically larger at fixed positive $g_r$. The present result establishes the spectral ingredient of that argument; it does not locate the full-model boundary or control the ultraviolet/infrared mixing of its correlation functions.

Section~\ref{sec:model} derives the exact eigenvalue model and Section~\ref{sec:largeN} its planar reduction to a Chern--Simons matrix model with a hard wall, where we show that for positive quartic coupling the planar equilibrium is unique and even, with no asymmetric phase and no first-order transition, and that the density has either one cut around the origin (S1) or two cuts placed symmetrically about it (S2). Section~\ref{sec:solution} solves both phases. An exact sum rule shows that the transition (\ref{eq:line-intro}) is of third order all along the line, and the planar free energy follows in closed form, up to the root of an elementary endpoint equation. Section~\ref{sec:shape} shows how the spectral width shapes the density: at small $g_4$ a central core and a peripheral condensate produce at most four maxima, without additional cuts or phase transitions, and the exact Taylor coefficients of the central density explain its near-linearity at the transition. Section~\ref{sec:negative} continues the one-cut saddle to $g_4<0$, where it ends on a line with the planar exponents of pure two-dimensional gravity that approaches the lower spectral edge; the separation of the two critical endpoints, $16g_r$ for the ladder (\ref{eq:ladder-intro}), measures the spectral width. Section~\ref{sec:series} explains the failure of the earlier perturbative lines: the weak-curvature expansion of (\ref{eq:line-intro}) converges for $g_4/g_r^2\ge32/\pi$, and its turning points approach this convergence boundary rather than the endpoint, while a conformal resummation of the same coefficients recovers the line and its endpoint. Section~\ref{sec:finiteN} tests the solution against independent full-matrix simulations, whose extrapolated transition points agree with (\ref{eq:line-intro}), and separates genuine finite-size response from the bias of finite-window fits.

\section{Exact angular reduction of the curvature interaction}\label{sec:model}

\subsection{The model}
We start from the Hermitian $N\times N$ matrix action \eqref{eq:SGW} on the truncated Heisenberg algebra \cite{BuricWohlgenannt2010,PBT25}. Here $\tr$ is the ordinary (unnormalised) trace and $\one$ denotes the identity matrix. The geometry is built from the truncated position matrices $X=(a+a^\dagger)/\sqrt{2N}$ and $Y=i(a^\dagger-a)/\sqrt{2N}$, where
$a=\sum_{n=1}^{N-1}\sqrt n\,|n\rangle\langle n+1|$ is the truncated annihilation operator. The kinetic term is the
double-commutator Laplacian and the curvature matrix is quadratic in $X$ and $Y$,
\begin{equation}\label{eq:K}
\mathcal{K}\Phi=[X,[X,\Phi]]+[Y,[Y,\Phi]],\qquad
\mathcal{R}=\frac{15}{2N}\,\one-8\big(X^2+Y^2\big).
\end{equation}
In the oscillator basis $|n\rangle$ the curvature is diagonal,
\begin{equation}\label{eq:Rosc}
\mathcal{R}=R+\frac{31}{2N}\,\one+8P_N,
\end{equation}
where $R$ is the equidistant matrix \eqref{eq:ladder-intro} and $P_N$ projects on the last basis vector: a ladder of $N-1$
levels of spacing $16/N$, shifted by $31/(2N)$, plus one level at $-8+31/(2N)$. For a matrix that is
diagonal in the same basis, $\Phi=\mathrm{diag}(\phi_1,\dots,\phi_N)$, the kinetic term is
\begin{equation}\label{eq:kin}
N\tr(\Phi \mathcal{K}\Phi)=2\sum_{n=1}^{N-1}n\,\big(\phi_{n+1}-\phi_n\big)^2 .
\end{equation}
It couples neighbouring curvature levels and penalises differences between the corresponding field eigenvalues, particularly changes of sign, thereby favouring sign alignment and providing a mechanism for the emergence of the asymmetric one-cut phase in the full model. The curvature term, in contrast, depends on $\Phi$ only through $\Phi^2$; it is sensitive to the orientation relative to the curvature matrix, but after angular integration depends only on the squared eigenvalues.

We study the model without the kinetic term and with the curvature matrix replaced by its equidistant ladder part,
\begin{equation}\label{eq:S}
Z_N=\int \dd{\Phi}\,e^{-S_N[\Phi]},\qquad S_N=N\tr\big(-g_rR\Phi^2-g_2\Phi^2+g_4\Phi^4\big).
\end{equation}
We denote the normalised free energy by $F_N=-N^{-2}\log Z_N$, up to coupling-independent normalisation terms, and its planar limit by $F=\lim_{N\to\infty}F_N$. Averages in this measure are denoted by $\langle\cdot\rangle_N$. The couplings
$g_2,g_4,g_r$ are $O(1)$; since the rescaling $\Phi\mapsto\sqrt{g_r}\Phi$ reduces the action to the ratios $g_2/g_r$ and $g_4/g_r^2$ (with the corresponding scaling of the density and a measure-normalisation term in the free energy), throughout the paper we quote numerical values of the original $g_2$ in units of $g_r$, of $g_4$ in units of $g_r^2$, and of eigenvalue moments of order $k$ in units of $g_r^{-k/2}$; the figures use the axes $g_2/g_r$ and $g_4/g_r^2$. Furthermore, in Section~\ref{sec:angular} we absorb $g_r$ into the curvature spectrum. The unmodified curvature matrix $\mathcal{R}$ differs from $R$ by a uniform $O(1/N)$ shift and an $O(1)$ rank-one perturbation, which affect the limiting empirical spectrum only at order $1/N$; we return
to it in Section~\ref{sec:rosc}. At fixed $g_4>0$ the planar free energies and limiting densities also coincide: since $\|\mathcal R-R\|_{\rm HS}=O(1)$, the bound
\begin{equation}\label{eq:sandwich}
\big|\tr[(\mathcal R-R)\Phi^2]\big|\le \|\mathcal R-R\|_{\rm HS}\sqrt{\tr\Phi^4}
\le \epsilon\tr\Phi^4+\frac{\|\mathcal R-R\|_{\rm HS}^2}{4\epsilon}
\end{equation}
with $\epsilon=N^{-1/2}$ sandwiches the oscillator model between ladder models at $g_4\pm g_r\epsilon$ up to an $O(N^{-1/2})$ normalised error, and continuity together with the uniqueness argument of Section~\ref{sec:largeN} gives the claim. The bound does not determine the leading finite-size shift.

Without the kinetic term, \eqref{eq:S} is the quartic Kontsevich model,
\begin{equation}\label{eq:kontsevich}
S_N=N\tr\big(E\Phi^2+g_4\Phi^4\big),\qquad E=\mathrm{diag}\Big(\frac{16g_rk}{N}-g_2\Big)_{k=1}^N ,
\end{equation}
with an equidistant external matrix $E$. At finite $N$, $E$ is positive definite for $g_2<16g_r/N$, indefinite for $16g_r/N<g_2<16g_r$, and negative definite for $g_2>16g_r$; at either equality it is semidefinite. The limiting spectral thresholds are $0$ and $16g_r$.

For positive $E$ the quartic Kontsevich model is solved by a rational map and blobbed topological recursion \cite{GrosseHockWulkenhaar,BranahlHockWulkenhaar2020,HockWulkenhaar2021}, including its genus-one free energy and negative-$g_4$ critical couplings \cite{BranahlHock2021,BranahlHockWulkenhaar2021}; our numerical comparison supports agreement in this domain and also covers the S1/S2 line at $g_2>16g_r$, where $E$ is negative definite (Section~\ref{sec:solution}).

\subsection{The angular integral}\label{sec:angular}
To simplify notation and connect with general external matrices, we absorb the curvature coupling $g_r>0$ into the curvature spectrum, denoting the eigenvalues of $-g_rR$ by $r_i$.
The matrix field and the remaining couplings retain their original normalisation. We denote the finite-$N$ mean by
$\mu_{r,N}=N^{-1}\sum_i r_i$ and introduce the planar mean and spectral half-width,
\begin{equation}\label{eq:curvature_parameters}
\mu_r=\lim_{N\to\infty}\mu_{r,N},\qquad
\sigma_r=\frac{r_{\max}-r_{\min}}{2},
\end{equation}
where $r_{\min}$ and $r_{\max}$ are the limiting extremal eigenvalues of $-g_rR$ and $\sigma_r$ is the half-width, not the standard deviation.
For an equidistant spectrum we have $\mu_r=(r_{\max}+r_{\min})/2$, so that
$r_{\max}=\mu_r+\sigma_r$ and $r_{\min}=\mu_r-\sigma_r$.

Diagonalising $\Phi=U\Lambda U^\dagger$ with $U\in U(N)$ and $\Lambda=\mathrm{diag}(\lambda_1,\ldots,\lambda_N)$ the real eigenvalue matrix, the curvature term is the only part of $S_N$ that depends on $U$. Including the Vandermonde Jacobian of the change of variables, we have
\begin{equation}\label{eq:Z-separated}
Z_N\propto\int\dd{\Lambda}\,\Delta^2(\lambda)\,
 e^{-N\tr(-g_2\Lambda^2+g_4\Lambda^4)}
 \int_{U(N)}\dd{U}\,e^{g_rN\tr(U^\dagger RU\Lambda^2)},
\end{equation}
where $\dd{\Lambda}=\prod_i\dd{\lambda_i}$ and $\Delta(a)=\prod_{i<j}(a_j-a_i)$. The angular integral is of HCIZ type \cite{HarishChandra1957,ItzyksonZuber1980},
\begin{equation}\label{eq:hciz-determinant}
\int_{U(N)}\dd{U}\,e^{g_rN\tr(U^\dagger RU\Lambda^2)}=\frac{\det\big[e^{-Nr_i\lambda_j^2}\big]}{(-N)^{N(N-1)/2}\,\Delta(r)\,\Delta(\lambda^2)}\prod_{p=1}^{N-1}p!,
\end{equation}
with the Haar measure normalised to one.
For the ladder \eqref{eq:ladder-intro}, $r_i=16g_ri/N=r_{\min}+i\delta_r$ ($i=1,\ldots,N$), with $r_{\min}=0$, $r_{\max}=16g_r$, $\mu_r=\sigma_r=8g_r$. In particular the first finite-$N$ eigenvalue is $r_{\min}+\delta_r$; exactly at finite $N$, $N\delta_r/2=\sigma_r$ and $\mu_{r,N}=\mu_r+\sigma_r/N$. The HCIZ determinant reads explicitly
\begin{equation}\label{eq:hciz-matrix}
\setlength{\arraycolsep}{3pt}
\det\big[e^{-Nr_i\lambda_j^2}\big]
=\begin{vmatrix}
 e^{-N(r_{\min}+\delta_r)\lambda_1^2}&\cdots&e^{-N(r_{\min}+\delta_r)\lambda_j^2}&\cdots&e^{-N(r_{\min}+\delta_r)\lambda_N^2}\\
 e^{-N(r_{\min}+2\delta_r)\lambda_1^2}&\cdots&e^{-N(r_{\min}+2\delta_r)\lambda_j^2}&\cdots&e^{-N(r_{\min}+2\delta_r)\lambda_N^2}\\
 \vdots&\ddots&\vdots&\ddots&\vdots\\
 e^{-Nr_{\max}\lambda_1^2}&\cdots&e^{-Nr_{\max}\lambda_j^2}&\cdots&e^{-Nr_{\max}\lambda_N^2}
\end{vmatrix}.
\end{equation}
Factoring the common exponential $e^{-N(r_{\min}+\delta_r)\lambda_j^2}$ from each $j$-th column and using $N\delta_r=2\sigma_r$, we obtain a Vandermonde determinant:
\begingroup\setlength{\arraycolsep}{3pt}
\begin{align}
\det\big[e^{-Nr_i\lambda_j^2}\big]
&=e^{-N(r_{\min}+\delta_r)\sum_j\lambda_j^2}
\begin{vmatrix}
1&\cdots&1&\cdots&1\\
e^{-2\sigma_r\lambda_1^2}&\cdots&e^{-2\sigma_r\lambda_j^2}&\cdots&e^{-2\sigma_r\lambda_N^2}\\
\vdots&\ddots&\vdots&\ddots&\vdots\\
e^{-2(N-1)\sigma_r\lambda_1^2}&\cdots&e^{-2(N-1)\sigma_r\lambda_j^2}&\cdots&e^{-2(N-1)\sigma_r\lambda_N^2}
\end{vmatrix}
\notag\\[1.0\baselineskip]
&=e^{-N(r_{\min}+\delta_r)\sum_j\lambda_j^2}
\prod_{i<j}\big(e^{-2\sigma_r\lambda_j^2}-e^{-2\sigma_r\lambda_i^2}\big).
\label{eq:hciz-vandermonde}
\end{align}
\endgroup
Expressing the differences of exponentials in terms of hyperbolic sines and cancelling the constants in \eqref{eq:hciz-determinant} gives
\begin{equation}\label{eq:hciz}
\int_{U(N)}\dd{U}\,e^{g_rN\tr(U^\dagger RU\Lambda^2)}
=e^{-(N\mu_r+\sigma_r)\tr\Lambda^2}
\prod_{i<j}\frac{\sinh[\sigma_r(\lambda_i^2-\lambda_j^2)]}{\sigma_r(\lambda_i^2-\lambda_j^2)}.
\end{equation}
The same factorisation holds for any arithmetic spectrum: its finite-$N$ mean determines the mass shift, and its limiting half-width the planar pair interaction. A mass renormalisation alone would miss the latter effect.
Every factor is positive, and the interaction coefficient $\sigma_r$ is independent of $N$, so the logarithm of the pair product contributes at order $N^2$, as does the one-body action.

The factorisation and its planar limit rely on three properties:
\begin{enumerate}
\item Only the curvature coupling depends on the angular variables. It has the form $\tr(U^\dagger R U F(\Lambda))$ with $F(\Lambda)=\Lambda^2$, so the integral is of HCIZ type. The kinetic term breaks this structure because $\tr(\Phi\mathcal K\Phi)$ depends on $U$ through both factors of $\Phi$.
\item The spectrum is arithmetic. For a general spectrum the HCIZ determinant does not factorise into pairs. In eq.~(4.10) of Ref.~\cite{PBT25} the angular reduction was written with $\Delta^2(\Lambda)/\Delta(\Lambda^2)$ and one-body factors, and set aside because $\Delta(\Lambda^2)$ is not sign-definite. In the complete determinant the factors $\sinh[\sigma_r(\lambda_i^2-\lambda_j^2)]$ cancel the sign and zeros of that denominator pair by pair.
\item The spacing is $O(N^{-1})$, with fixed nonzero planar spectral width, so the new pair interaction enters at the same order as the potential and Vandermonde repulsion.
\end{enumerate}
The arithmetic spectrum has a geometric origin: up to a constant and scale, $-8(X^2+Y^2)$ is the truncated harmonic-oscillator Hamiltonian with equidistant levels except for its top level. This oscillator origin of the GW curvature term is what makes the model solvable. A single displaced level can also be integrated exactly (Appendix~\ref{app:rosc}).

\subsection{The eigenvalue model}\label{sec:eigenmodel}
Substituting \eqref{eq:hciz} into \eqref{eq:Z-separated} gives
\begin{equation}\label{eq:Seff}
\begin{aligned}
Z_N&\propto\int \dd{\Lambda}\,\exp\Big\{-N\sum_i\Big[-\Big(g_2-\mu_r-\frac{\sigma_r}{N}\Big)\lambda_i^2+g_4\lambda_i^4\Big]\Big\}\times{}\\
&\quad\times\prod_{i<j}(\lambda_i-\lambda_j)^2\,\frac{\sinh[\sigma_r(\lambda_i^2-\lambda_j^2)]}{\sigma_r(\lambda_i^2-\lambda_j^2)} .
\end{aligned}
\end{equation}
The finite-$N$ mean shifts the mass to $g_2-\mu_{r,N}$, while the curvature-induced pair interaction is fixed by $\sigma_r$. The Vandermonde Jacobian partially cancels the HCIZ denominator, leaving a Schur Pfaffian for even $N$:
\begin{equation}\label{eq:Z-pfaffian}
Z_N\propto\int\dd{\Lambda}\,e^{-N\tr[(\mu_{r,N}-g_2)\Lambda^2+g_4\Lambda^4]}
\operatorname{Pf}\left[\frac{\lambda_j-\lambda_i}{\lambda_j+\lambda_i}\right]
\prod_{i<j}\frac{\sinh[\sigma_r(\lambda_j^2-\lambda_i^2)]}{\sigma_r}.
\end{equation}
Its apparent poles are cancelled by the sinh factors, which form a Vandermonde determinant in $e^{2\sigma_r\lambda_i^2}$ up to one-body factors. By de Bruijn's formula \cite{deBruijn1955}, $Z_N$ is then a Pfaffian of moments. We use this structure in a separate finite-$N$ investigation; \eqref{eq:Seff} is the manifestly nonsingular form used in the planar reduction below.

Returning to \eqref{eq:Seff}, its only explicit $N$-dependence beyond the overall factor $N$ is the mass term. After
$g_2\to g_2+\sigma_r/N$ the model is a log-gas with Vandermonde exponent two (Dyson index two) with an $N$-independent smooth pair interaction. In the regular one-cut regime, assuming a regular genus expansion up to coupling-independent normalisation terms,
\begin{equation}
F_N(g_2+\sigma_r/N)=F(g_2)+O(N^{-2}).
\end{equation}
A smooth observable $\mathcal O$ generated by a source for which the same regular expansion holds approaches its planar average $\langle\mathcal O\rangle_\infty$ as
\begin{equation}\label{eq:shift}
\langle\mathcal O\rangle_N=\langle\mathcal O\rangle_\infty\big|_{g_2\to g_2-\frac{\sigma_r}{N}}+O(N^{-2}).
\end{equation}
The compensation of the mass shift is exact; the $O(N^{-2})$ remainder relies on the regular expansion and is not claimed at the transition or in the two-cut regime. This is the origin of the $\sigma_r/N$ shifts that appear throughout Section~\ref{sec:finiteN}.

\subsection{Weak curvature}\label{sec:weak}
Expanding the effective curvature action $S_{R,\text{eff}}[\Lambda]$ (minus the logarithm of \eqref{eq:hciz}) using
\begin{equation}
    \log\frac{\sinh x}{x}=\sum_{k\ge1}\frac{2^{2k}B_{2k}}{2k(2k)!}x^{2k},\qquad |x|<\pi,
\end{equation}
where $B_{2k}$ are Bernoulli numbers, and writing
$\sum_{i<j}(\lambda_i^2-\lambda_j^2)^{2k}$ through traces gives the effective action of the curvature term to all orders,
\begin{equation}\label{eq:allorders}
S_{R,\text{eff}}[\Lambda]=(N\mu_r+\sigma_r)\tr\Lambda^2-\sum_{k\ge1}\frac{2^{2k}B_{2k}}{2k\,(2k)!}\,\frac{\sigma_r^{2k}}{2}
\sum_{m=0}^{2k}(-1)^m\binom{2k}{m}\tr\Lambda^{2m}\tr\Lambda^{4k-2m}.
\end{equation}
As a formal series, this reproduces through $O(g_r^6)$ every coefficient of the perturbative effective action, eqs.~(4.21)--(4.22) of
Ref.~\cite{PBT25}, and gives all higher orders. Apart from the mass term the expansion is even in $g_r$, in agreement with the vanishing of the odd orders proved from the reflection symmetry of the curvature spectrum in Ref.~\cite{PrekratEtAlCORFU2023}. The series is pointwise in the eigenvalue configuration; its radius does not justify termwise expansion over unbounded matrix configurations.

\section{Planar equilibrium and phase structure}\label{sec:largeN}

Before solving for the density, we establish three structural properties: symmetry, uniqueness and connected radial support. They already exclude an asymmetric equilibrium and additional macroscopic cuts for positive quartic coupling. All statements in this section concern the planar equilibrium at fixed confining couplings; we do not exchange the limits $N\to\infty$ and $g_4\to0$. We use the eigenvalue density
$\rho(\lambda)$, normalised on $\mathbb R$, and introduce the Chern--Simons variable $u$ and its density $\rhosq$ directly,
\begin{equation}
 u=2\sigma_r\lambda^2,\qquad \rhosq(u)\dd{u}=[\rho(\lambda)+\rho(-\lambda)]\dd{\lambda}\quad(\lambda>0).
\end{equation}
We write $\dd\rho=\rho(\lambda)\dd\lambda$, $\dd\rhosq=\rhosq(u)\dd u$, both of unit mass, and use primes for the second eigenvalue in the same coordinate system. The moments are $m_k=\int\lambda^k\dd\rho$ and $m_{k,N}=N^{-1}\langle\tr\Phi^k\rangle_N$. We also introduce the parameters
\begin{equation}\label{eq:csparameters}
 t=\frac{\sigma_r^2}{g_4},\qquad u_0=\frac{\sigma_r(g_2-\mu_r)}{g_4}.
\end{equation}
At zero quartic coupling the combinations $1/t$ and $u_0/t=(g_2-\mu_r)/\sigma_r$ are understood by continuity.

For the planar variational limit of \eqref{eq:Seff}, write
$V(\lambda)=g_4\lambda^4-(g_2-\mu_r)\lambda^2$ and define the energy kernel
\begin{equation}\label{eq:pair-kernel}
\mathcal F(\lambda,\lambda')=\frac{V(\lambda)+V(\lambda')}{2}-\log|\lambda-\lambda'|-\frac12\log\frac{\sinh[\sigma_r(\lambda^2-\lambda'^2)]}{\sigma_r(\lambda^2-\lambda'^2)}.
\end{equation}
The energy kernel combines the single-eigenvalue potentials with the Vandermonde and curvature-induced pair interactions.
The ratio equals one by continuity when $\lambda^2=\lambda'^2$.
The kernel $\mathcal F$ is lower semicontinuous and coercive: $\mathcal F\ge a(\lambda^4+\lambda'^4)-b$ with $a>0$ for $g_4>0$, since $0\le\log(\sinh x/x)\le |x|$; the bound is quadratic for $g_4=0$, $g_2<r_{\min}$, by $|\lambda^2-\lambda'^2|\le\lambda^2+\lambda'^2$. Adapting the standard logarithmic-gas argument \cite{BenArousGuionnet1997,BorotGuionnetKozlowski2015}, retain the integrable factor $e^{-\sum_i V(\lambda_i)}$ and truncate $\mathcal F$ from above in the pair sum, with the omitted diagonal costing $O(N)$ at fixed truncation. The finite-size quadratic shift in \eqref{eq:Seff} is nonnegative; coercivity ensures tightness as the truncation is removed. Jensen's inequality on independent samples from smooth compactly supported trial densities gives the reverse bound (entropy and the shift cost $O(N)$); these densities approximate finite-energy measures. Thus $F_N$ converges to the minimum of $F[\rho]=\iint\mathcal F(\lambda,\lambda')\dd\rho\mkern1mu\dd\rho'$ with the normalisation of Section~\ref{sec:model}. Upper bounds restricted to closed sets of empirical measures give concentration at the minimiser (unique by Section~\ref{sec:unique}). For $g_4>0$ the sandwich \eqref{eq:sandwich} holds for restricted integrals too: the strict variational gap persists under vanishing quartic shifts, yielding the same limiting density for $\mathcal R$.

\subsection{Symmetry and the hard-wall reduction}

Split the eigenvalue density into its even and odd parts, $\rho=\rho_s+\rho_a$, with $\rho_{s,a}(\lambda)=[\rho(\lambda)\pm\rho(-\lambda)]/2$. The change of variables gives
\begin{equation}\label{eq:sigmarho}
\rhosq(u)=\frac{\rho(\sqrt{u/(2\sigma_r)})+\rho(-\sqrt{u/(2\sigma_r)})}{2\sqrt{2\sigma_r u}}
=\frac{\rho_s(\sqrt{u/(2\sigma_r)})}{\sqrt{2\sigma_r u}}.
\end{equation}
For an even density, $\rho(\lambda)=2\sigma_r|\lambda|\rhosq(2\sigma_r\lambda^2)$. Because of the Jacobian, a density that is finite
and non-zero at $\lambda=0$ gives $\rhosq(u)\simeq\rho(0)/\sqrt{2\sigma_r u}$, an inverse-square-root edge at the wall $u=0$.

The key to the reduction is that the Vandermonde repulsion of an even density combines with the HCIZ denominator, leaving a logarithmic interaction in the squared eigenvalues. The potential and hyperbolic interaction depend only on $\rho_s$, while the Vandermonde cross terms vanish by parity. For the even part, the identity
\begin{equation}
\log|\lambda-\lambda'|+\log|\lambda+\lambda'|=\log|\lambda^2-\lambda'^2|
\end{equation}
turns the Vandermonde term into $-\frac12\iint\log|\lambda^2-\lambda'^2|\dd{\rho_s^{\vphantom{\prime}}}\mkern1mu\dd{\rho_s^{\prime}}$,
which cancels the denominator of the hyperbolic-sine factor in \eqref{eq:Seff}. In the variable $u$ the planar free-energy functional splits into
\begin{equation}\label{eq:Fsplit}
F[\rho]=F[\rhosq]-\iint\log|\lambda-\lambda'|\dd{\rho_a^{\vphantom{\prime}}}\mkern1mu\dd{\rho_a^{\prime}},
\end{equation}
\begin{equation}\label{eq:Fmu}
F[\rhosq]=\int\left(\frac{u^2}{4t}-\frac{g_2-\mu_r}{2\sigma_r}u\right)\dd{\rhosq}
-\frac12\iint\log\left|2\sinh\frac{u-u'}2\right|\dd{\rhosq}\mkern1mu\dd{\rhosqprime}
+\frac12\log(2\sigma_r).
\end{equation}
For $g_4>0$, up to a factor $1/2$ and an additive constant, \eqref{eq:Fmu} is the Chern--Simons functional with Gaussian potential centred at $u_0$ and wall $u=0$ \cite{Marino2004CS,AKMV2004,Tierz2004}. The interaction can also be reduced to an ordinary logarithmic kernel, as used below.

Since $\rho_a$ has zero total mass, its logarithmic energy, the last term of \eqref{eq:Fsplit}, is
positive unless $\rho_a=0$ \cite{SaffTotik1997}, so every minimiser of $F[\rho]$ is even: the asymmetric phase is
never the planar equilibrium, for any couplings for which an equilibrium exists.
Whenever the minimum exists, the equilibrium value is
\begin{equation}
F=\min_\rho F[\rho]=\min_{\rhosq} F[\rhosq].
\end{equation}
The argument uses only that the angular integral depends on $\Lambda^2$, so, provided the planar angular functional exists, it holds for any curvature matrix entering
through $\tr(R\Phi^2)$, $\Rosc$ included; it does not extend to the kinetic term, which depends on the relative signs of the eigenvalues.

\subsection{Convexity, uniqueness and the absence of first-order transitions}\label{sec:unique}

Uniqueness follows from strict convexity, which becomes manifest in the variable $x=e^{-u}$. Introduce the map $T:u\mapsto x=e^{-u}\in(0,1]$. For a measure $\eta$, its pushforward $T_\#\eta$ is defined by $(T_\#\eta)(A)=\eta(T^{-1}(A))$ for measurable sets $A$. The kernel becomes
\begin{equation}
\log\left|2\sinh\frac{u-u'}2\right|=\log|x-x'|-\frac12\log(xx').
\end{equation}
For two distinct probability measures $\rhosq_1,\rhosq_2$ of finite energy and finite first moment in $u$, set $\tau=\rhosq_1-\rhosq_2$. The second variation is
\begin{equation}\label{eq:kernel}
\begin{aligned}
 &-\iint\log\left|2\sinh\frac{u-u'}2\right|\dd{\tau(u)}\mkern1mu\dd{\tau(u')}\\
 &\qquad=-\iint\log|x-x'|\dd{(T_\#\tau)(x)}\mkern1mu\dd{(T_\#\tau)(x')}>0 .
\end{aligned}
\end{equation}
The separable terms cancel because $\tau$ has zero total mass. Its pushforward $T_\#\tau=T_\#\rhosq_1-T_\#\rhosq_2$ also has zero mass and is nonzero since $T$ is injective. The strict inequality follows from positivity of logarithmic energy \cite{SaffTotik1997}. The functional is therefore strictly convex, for either sign of $g_4$, since $g_4$ does not enter the second variation.

The second variation also has a transparent physical reading. Since
\begin{equation}\label{eq:kernel-split}
-\log\left|2\sinh\frac{y}2\right|=-\frac{|y|}2+\sum_{n\ge1}\frac{e^{-n|y|}}{n},
\end{equation}
the hyperbolic kernel is a one-dimensional Coulomb repulsion, linear in $|u-u'|$, plus a screened part that carries the logarithmic short-distance repulsion; each part is separately positive on measures of zero mass. The linear part also governs confinement. Far outside the support it adds a constant slope $-1$ to the rescaled effective potential $\widetilde V_{\rm eff}$ (twice the first variation of \eqref{eq:Fmu}), on top of the slope $-(g_2-\mu_r)/\sigma_r$ of the one-body term. At $g_4=0$ the net slope is $-(g_2-r_{\min})/\sigma_r$: the long-range part of the curvature interaction lowers the confinement threshold from the mean $\mu_r$ to the lower spectral edge $r_{\min}$. This is the origin of the existence condition below, and of the lower-edge endpoint of the negative-quartic line (Section~\ref{sec:negative}).

A compactly supported equilibrium exists for $g_4>0$ or for $g_4=0$ with $g_2<r_{\min}$; the functional is unbounded below for $g_4<0$ or $g_4=0$, $g_2>r_{\min}$. At the marginal point $g_4=0$, $g_2=r_{\min}$, compact support is lost but the equilibrium still exists: under $T$ the one-body term in \eqref{eq:Fmu} cancels the separable part of the interaction, leaving the logarithmic energy of $T_\#\rhosq$ on $[0,1]$ plus $\frac12\log(2\sigma_r)$, minimised by the arcsine law $\dd{x}/[\pi\sqrt{x(1-x)}]$ \cite{SaffTotik1997}. Transforming back,
\begin{equation}\label{eq:marginal-density}
\rhosq(u)=\frac{1}{\pi\sqrt{e^u-1}},\qquad
\rho(\lambda)=\frac{2\sigma_r|\lambda|}{\pi\sqrt{e^{2\sigma_r\lambda^2}-1}}.
\end{equation}
The marginal density has finite polynomial moments, $m_2=\log2/\sigma_r$, and variational energy $\frac12\log(8\sigma_r)$, which the Gaussian integral reproduces independently.\footnote{In the eigenvalue normalisation of \eqref{eq:Fmu}, the limit of the Gaussian integral is $\frac34+\frac12\int_0^1\!\int_0^1\log[2\sigma_r(x+y)]\dd{x}\mkern1mu\dd{y}=\frac12\log(8\sigma_r)$. The finite ladder is Gaussian at these couplings, and direct summation of its element variances gives $m_{2,N}=\log2/\sigma_r-\log N/(2\sigma_rN)+O(N^{-1})$; full convergence of the marginal empirical measure is not assumed.}

Uniqueness has a thermodynamic consequence. The potential in \eqref{eq:Fmu} is affine in
$(g_2,g_4)$, so the planar free energy $F$ is concave;
since the minimiser is unique and depends continuously on the couplings, $F$ is continuously differentiable on
$g_4>0$. Denoting derivatives with respect to the action couplings by $\partial_i=\partial/\partial g_i$ ($i=2,4,r$), at fixed remaining couplings, we have
\begin{equation}\label{eq:dF0}
\partial_2 F=-m_2,\qquad
\partial_4 F=m_4 .
\end{equation}
There is no first-order transition anywhere in the half-plane $g_4>0$. Moreover, in the regular confining regime these moments are the limits of the corresponding finite-$N$ averages, since the concave free energies converge and the limit is differentiable.

\subsection{A single interval in \texorpdfstring{$u$}{u}, one or two cuts in \texorpdfstring{$\lambda$}{lambda}}

On its support the minimiser satisfies the Euler--Lagrange equation of \eqref{eq:Fmu}, differentiated along the support,
\begin{equation}\label{eq:saddle}
\frac{u-u_0}{t}=\PV\int \dd{u'}\,\rhosq(u')\coth\frac{u-u'}{2},
\end{equation}
where $\PV$ denotes the Cauchy principal value and $(u-u_0)/t$ is understood as $u/t-(g_2-\mu_r)/\sigma_r$ at zero quartic coupling. This is the hard-wall Chern--Simons saddle-point equation.
Off the support the effective potential $\widetilde V_{\rm eff}(u)$, twice the first variation of \eqref{eq:Fmu} (up to an additive constant), must not fall below its support value. Its second derivative is
\begin{equation}\label{eq:vpp}
\widetilde V_{\rm eff}''(u)=\frac1t+\frac12\int\frac{\rhosq(u')\dd{u'}}{\sinh^2\frac{u-u'}{2}}>0
\qquad(g_4\ge0).
\end{equation}
In any gap, strict convexity would force $\widetilde V_{\rm eff}$ below its common support value, contradicting equilibrium. Thus the support is one interval, corresponding to one or two symmetric cuts in $\lambda$, with nonnegative eigenvalue endpoints $\lambda_\pm$. In the exponential coordinate $\Uexp=e^u$, the corresponding endpoints are defined together by
\begin{equation}\label{eq:endpoint_map}
u_\pm=2\sigma_r\lambda_\pm^2,\qquad \Uexp_\pm=e^{u_\pm},\qquad \Uexp_0=e^{u_0}.
\end{equation}
Throughout, the same subscript $-$ or $+$ identifies the same inner or outer radial edge in each coordinate; the reflected eigenvalue cut has the opposite signs. Free edges must be soft: an inverse-square-root divergence would make $\widetilde V_{\rm eff}$ fall just outside a free edge. Conversely, soft free edges and \eqref{eq:vpp} ensure the exterior variational inequality for a nonnegative one-interval solution.

Only two such types of compactly supported equilibrium exist away from the critical line: S2, with both edges soft and $u_->0$, and S1, with a hard edge at the wall,
so that $\rho(0)>0$, and a soft upper edge. Section~\ref{sec:solution} constructs both and finds S2 admissible
exactly for $g_2\ge g_2^*$, and S1 admissible exactly for
$g_2\le g_2^*$, with $g_2^*$ given by \eqref{eq:line}.
On the transition line the lower edge of S2 reaches the wall and the hard-edge coefficient of S1 vanishes,
so the two solutions coincide. By uniqueness the two cannot both be admissible off the line, so for
$g_4>0$ there are exactly two phases, S1 below the line and S2 above it. Three or more cuts therefore never occur at fixed positive quartic coupling in the planar limit. This includes the small-$g_4$ region where the one-cut density has three or four maxima (Section~\ref{sec:shape}): the intervening dips remain strictly positive.

\section{Exact solution and thermodynamics}\label{sec:solution}

\subsection{Construction of the densities}\label{app:resolvent}
The exponential coordinate turns the hyperbolic interaction into an ordinary Cauchy kernel, and a conformal map sends the two sides of the cut to the imaginary axis. With $\Uexp=e^u$,
\begin{equation}
\coth\frac{u-u'}{2}=\frac{\Uexp+\Uexp'}{\Uexp-\Uexp'}=1+\frac{2\Uexp'}{\Uexp-\Uexp'},
\end{equation}
and the wall sits at $\Uexp=1$. Using the endpoint correspondence \eqref{eq:endpoint_map}, define the resolvent for complex $\zeta$ off $[\Uexp_-,\Uexp_+]$
\begin{equation}
\omega(\zeta)=\int\frac{\rhosq(\log\Uexp')\dd{\Uexp'}}{\zeta-\Uexp'}.
\end{equation}
Using the normalisation of $\rhosq$, the saddle-point equation \eqref{eq:saddle} becomes
\begin{equation}\label{eq:hilbert}
\PV\int\frac{\rhosq(\log\Uexp')\dd{\Uexp'}}{\Uexp-\Uexp'}=\frac{\log(\Uexp/\Uexp_0)-t}{2t}.
\end{equation}
The resolvent is analytic off the cut, with $\omega(\infty)=0$, $\omega(0)=-1$ and
\begin{equation}
\omega(\Uexp\pm i0)=\frac{\log(\Uexp/\Uexp_0)-t}{2t}\mp i\pi\rhosq(\log\Uexp).
\end{equation}

Write $w=(u_+-u_-)/2$ for the half-width. The cut is $[\Uexp_-,\Uexp_+]$ in the exponential plane. The conformal variable
\begin{equation}
\xi=\sqrt{\frac{\zeta-\Uexp_+}{\zeta-\Uexp_-}},\qquad \xi(\infty)=1,\qquad
\xi(0)=e^w
\end{equation}
has $\mathrm{Re}\,\xi>0$ off the cut and is purely imaginary on it. It maps the two sides of the cut to the imaginary axis, so that a logarithm supplies the required real boundary value and homogeneous terms supply possible endpoint singularities. Since on the cut
\begin{equation}
\log\Uexp=2\mathrm{Re}\log\frac{\sqrt{\Uexp_+}+\xi\sqrt{\Uexp_-}}{1+\xi},
\end{equation}

the solution allowing inverse-square-root edges is (with real homogeneous coefficients $c_\pm$)
\begin{equation}\label{eq:omega}
\omega(\zeta)=\frac1t\log\frac{\sqrt{\Uexp_+}+\xi\sqrt{\Uexp_-}}{(1+\xi)\sqrt{\Uexp_0}}
-\frac12+c_+\xi+\frac{c_-}{\xi}.
\end{equation}
The homogeneous terms encode hard edges: $c_+\xi$ at the lower endpoint and $c_-/\xi$ at the upper one. A free edge is soft; only the wall fixes $u_-=0$ and permits $c_+\ne0$ \cite{Chekhov2006}. Taking the discontinuity gives the common density in $u$,
\begin{equation}\label{eq:sigmagen}
\rhosq(u)=\frac1{\pi t}\arccos\frac{\cosh\frac{2u-u_+-u_-}{4}}{\cosh\frac w2}
-\frac{c_+}{\pi}\sqrt{\frac{e^{u_+}-e^u}{e^u-e^{u_-}}}
+\frac{c_-}{\pi}\sqrt{\frac{e^u-e^{u_-}}{e^{u_+}-e^u}}.
\end{equation}
The two remaining unknowns in each phase are fixed by $\omega(\infty)=0$ and $\omega(0)=-1$.

\subsection{S2: two soft edges}
With $c_\pm=0$ the conditions fix the centre and width, and $\rhosq$ is Mari\~no's
density \cite{Marino2004CS},
\begin{equation}\label{eq:s2}
\rhosq(u)=\frac{1}{\pi t}\arccos\left(e^{-t/2}\cosh\frac{u-u_0}{2}\right),\qquad|u-u_0|\le w,
\qquad\cosh\frac w2=e^{t/2}.
\end{equation}
The support is $[u_-,u_+]$ with $u_\pm=u_0\pm w$, corresponding to two cuts in $\lambda$ for $u_->0$. Integrating \eqref{eq:saddle} against $\rhosq$ removes the antisymmetric kernel, so
\begin{equation}\label{eq:s2moment}
m_2=\frac{g_2-\mu_r}{2g_4}\qquad\text{in S2},
\end{equation}
the two-cut value of the pure quartic model at the shifted quadratic coupling $g_2-\mu_r$. S2 is admissible while $u_0\ge w$; at equality its inner edge reaches the wall.

\subsection{S1: a hard edge at \texorpdfstring{$\lambda=0$}{lambda=0}}
With $u_-=0$ (hence $u_+=2w$) and a hard edge there, define the dimensionless distance from the upper curvature edge $\gamma_r=1-u_0/t=(r_{\max}-g_2)/\sigma_r$. This distance is positive for $g_2<r_{\max}$ and is distinct from the relative distance $\gamma$ from the transition line defined below. The solution is
\begin{equation}\label{eq:s1}
\rhosq(u)=\frac{\epsilon_-}{2\pi}\sqrt{\frac{1-e^{u-u_+}}{e^u-1}}
+\frac1{\pi t}\arccos\frac{\cosh\frac{u-w}{2}}{\cosh\frac w2},
\qquad 0<u<u_+,
\end{equation}
where
\begin{equation}
\epsilon_-=\gamma_r+\frac2t\log\frac{2}{1+e^{-u_+/2}},
\end{equation}
and $u_+$ is fixed by the normalisation
\begin{equation}\label{eq:norm}
\frac{\epsilon_-}{2}(1-e^{-w})+\frac2t\log\cosh\frac w2=1.
\end{equation}
The two terms in \eqref{eq:norm} are the respective masses of the two contributions in \eqref{eq:s1}; their small-$g_4$ interpretation is discussed in Section~\ref{sec:core}.
The hard-edge coefficient $\epsilon_-$ gives the wall behaviour $\rhosq\simeq \epsilon_-\sqrt{1-e^{-u_+}}/(2\pi\sqrt u)$, so that
\begin{equation}\label{eq:rho0}
\rho(0)=\frac{\sqrt{\sigma_r/2}}{\pi}\,\epsilon_-\sqrt{1-e^{-u_+}}.
\end{equation}
At the soft edge, as $u\to u_+$,
\begin{equation}
\rhosq\simeq\frac{\epsilon_+}{2\pi}\sqrt{\frac{u_+-u}{1-e^{-u_+}}},\qquad \epsilon_+=\epsilon_-e^{-u_+/2}+\frac2t(1-e^{-u_+/2}).
\end{equation}
The subscripts of $\epsilon_\pm$ label the soft ($+$) and hard ($-$) edges; both coefficients depend on $u_+$. Written with $1/t$ and $\gamma_r$, \eqref{eq:s1}--\eqref{eq:norm} are regular at $g_4=0$ and hold for both signs of $g_4$;
at $g_4=0$, \eqref{eq:norm} gives $u_+=2\log[\gamma_r/(\gamma_r-2)]$, which requires $g_2<r_{\min}$ for a finite endpoint; the limiting density at equality is \eqref{eq:marginal-density}.
For $g_4>0$ the $\arccos$ term of \eqref{eq:s1} is positive, so S1 is admissible as long as $\epsilon_-\ge0$.

As a numerical cross-check, for $g_2\le r_{\min}$, where the limiting external spectrum is nonnegative, a discretisation of the planar equation of Grosse, Hock and Wulkenhaar
\cite{GrosseHockWulkenhaar}, with the external matrix $E$ of \eqref{eq:kontsevich} and quartic coupling $4g_4$ in their convention, reproduces $m_2$ from \eqref{eq:s1} at the sampled couplings, including the formal continuation to negative $g_4$. At $g_r=1$, $g_2=-4$, $g_4=5$, for example, the extrapolated planar two-point average $N^{-2}\sum_{a,b}G_{ab}$ and \eqref{eq:s1} both give $m_2\simeq0.041783059$. Continued in $g_2$ through indefinite and negative-definite $E$, the solution remains consistent with S1 and approaches the line \eqref{eq:line}, where the smallest auxiliary rational-map parameters, rather than the smallest bare $E_i$, tend to zero. This comparison is numerical; an analytic identification across the indefinite region remains open.

\subsubsection{Solution of the constrained Stieltjes--Wigert saddle}\label{sec:sw}
We now solve the finite-coupling saddle of Ref.~\cite{SantilliTierz}. For $t>0$, introduce the Stieltjes--Wigert eigenvalue coordinate $v=e^{u+t-u_0}$, wall position $z=e^{t-u_0}>0$ and density $\rho_{\rm SW}(v)=\rhosq(\log(v/z))/v$.
The 't Hooft coupling $t$ is the same in both ensembles, without any rescaling, while the displacement $u_0$ is absorbed into the wall position. In terms of the original couplings,
\begin{equation}
 t=\frac{\sigma_r^2}{g_4},\qquad z=\exp\left[\frac{\sigma_r(r_{\max}-g_2)}{g_4}\right],
\end{equation}
i.e.\ $t=64g_r^2/g_4$ and $z=\exp[8g_r(16g_r-g_2)/g_4]$ for the GW curvature ladder. Using $\coth[(u-u')/2]=2v/(v-v')-1$, equation \eqref{eq:saddle} becomes
\begin{equation}\label{eq:sw_mapping}
 \PV\int_z^{z\Uexp_+}\frac{\rho_{\rm SW}(v')\dd{v'}}{v-v'}=\frac{\log v}{2tv},
\end{equation}
for an active wall. This is precisely equation (4.17) of Ref.~\cite{SantilliTierz}, analysed there in two limiting regimes. In the Stieltjes--Wigert coordinate, \eqref{eq:s1} gives
\begin{equation}\label{eq:sw_density}
v\rho_{\rm SW}(v)=\frac{\epsilon_-}{2\pi}\sqrt{\frac{1-v/(z\Uexp_+)}{v/z-1}}
+\frac1{\pi t}\arccos\frac{v+z\sqrt{\Uexp_+}}{\sqrt{vz}(1+\sqrt{\Uexp_+})},
\qquad z<v<z\Uexp_+.
\end{equation}
Here $\epsilon_-=t^{-1}\log[4z/(1+e^{-w})^2]$ and $\Uexp_+=e^{2w}$, with $w$ fixed by \eqref{eq:norm}. The critical wall position is
\begin{equation}
z_c=e^{t-2\operatorname{arccosh}(e^{t/2})}=\frac{1}{(1+\sqrt{1-e^{-t}})^2}.
\end{equation}
The wall is active for $z>z_c$; for $z\le z_c$ the unconstrained density \eqref{eq:s2} applies after the same change of variables. This identification concerns the planar equilibrium of the undeformed Stieltjes--Wigert ensemble, not the finite-$N$ Hermitian measure or the Schur-inserted generalisations of Ref.~\cite{SantilliTierz}.

\subsection{The exact S1/S2 boundary}
S2 ends when its inner edge reaches the wall, $u_0=w$; S1 ends when the hard-edge coefficient vanishes, $\epsilon_-=0$, where
$2\log\cosh(w/2)=t$ and $u_0=w$. Both give
\begin{equation}\label{eq:line}
g_2^*=\mu_r+\frac{2g_4}{\sigma_r}\operatorname{arccosh}\big(e^{\sigma_r^2/(2g_4)}\big).
\end{equation}
It reproduces the perturbative line, eq.~(4.23) of Ref.~\cite{PBT25}, order by order (Section~\ref{sec:series}). As
$g_4\to0^+$,
\begin{equation}\label{eq:triple}
g_2^*=r_{\max}+\frac{2\log2}{\sigma_r}\,g_4-\frac{g_4}{2\sigma_r}\,e^{-\sigma_r^2/g_4}+\dots,
\end{equation}
so the line ends at $g_4=0$, $g_2=r_{\max}$, which it approaches linearly. In the language of \eqref{eq:kontsevich},
$g_2=r_{\max}$ is the threshold for negative definiteness of $E$. This scale agrees with the triple-point estimate and bounds of eqs.~(4.5)--(4.7) of Ref.~\cite{PBT25}. Here it is the limiting endpoint of the S1/S2 line, not a triple point. Physically, the last classical curvature level becomes occupied when $g_2$ exceeds the upper spectral edge (Section~\ref{sec:core}), and the exact planar solution shows that the disappearance of the central spectral density approaches this same threshold as $g_4\to0^+$. At nonzero $g_4$ the boundary lies strictly above it. On the S1
side $\rho(0)$ vanishes linearly in the relative distance $\gamma=(g_2-g_2^*)/g_2^*<0$ of Ref.~\cite{PBT25},
\begin{equation}\label{eq:slope}
\rho(0)\simeq-a_1\cdot\gamma,\qquad a_1=\frac{g_2^*\big(1-e^{-t}\big)^{1/4}}{\pi\sqrt{2\sigma_r}},
\end{equation}
where $a_1$ is the negative of the linear Taylor coefficient, denoted $\#\gamma$ in Ref.~\cite{PBT25}. This reduces to the pure-quartic central density $-g_2^*\cdot\gamma/(\sqrt2\pi g_4^{1/4})$ as $\sigma_r\to0$. At the line the lower edge is soft
and $\rho\propto\lambda^2$ near $\lambda=0$. As $\sigma_r\to0$, the pure quartic line shifted by the spectral mean, $g_2=\mu_r+2\sqrt{g_4}$, is recovered; without curvature both $\mu_r$ and $\sigma_r$ vanish, giving $g_2=2\sqrt{g_4}$. The $g_4\to0$ S1 limit is discussed in Section~\ref{sec:core}.

\begin{figure}[!t]
\centering\includegraphics[width=\textwidth]{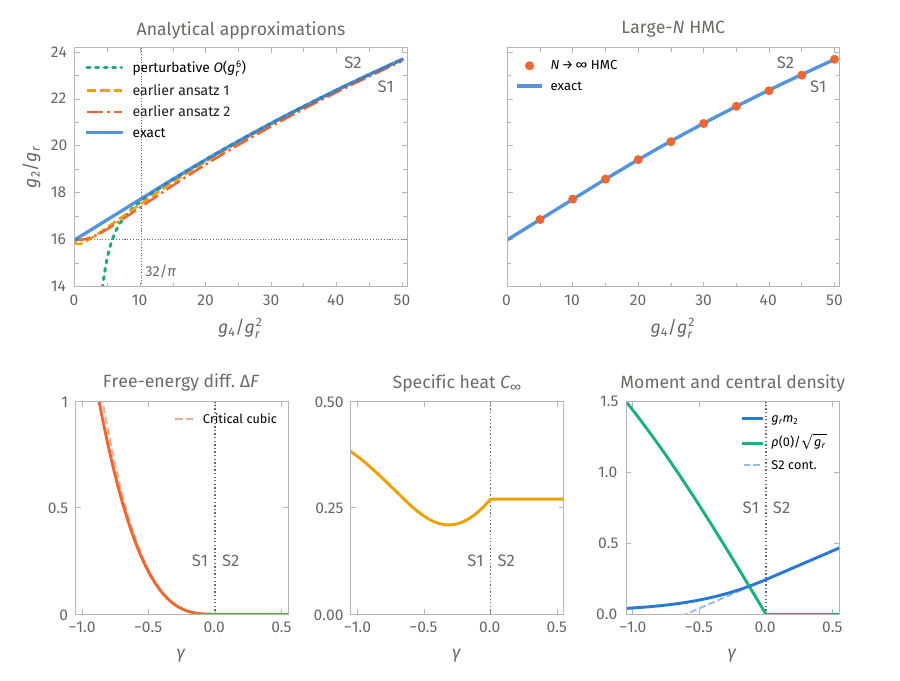}
\caption{S1/S2 transition and planar thermodynamics. Top left: exact line \eqref{eq:line} compared with the perturbative $O(g_r^6)$ line and the two ans\"atze of Ref.~\cite{PBT25} (its eqs.~(A.7) and (7.11)); dotted lines mark $x_c=32/\pi$ and $g_2=16g_r$. Top right: extrapolated HMC transition points (orange; residuals in Fig.~\ref{fig:hmc_low_g4}). Bottom, at $g_4=25g_r^2$ against $\gamma=(g_2-g_2^*)/g_2^*$ (dotted: $\gamma=0$): free-energy excess $\Delta F$ of S1 over the continued S2 branch, with its cubic approximation \eqref{eq:third} dashed; planar specific heat $C_\infty$; second moment $g_rm_2$ and central density $\rho(0)/\sqrt{g_r}$, with the continued S2 moment dashed. The central density vanishes linearly and the moment difference quadratically, giving the cubic excess; $C_\infty$ is continuous and changes slope without a latent heat.}\label{fig:line_comparison}\label{fig:thermodynamics}
\end{figure}

The exact boundary is compared with earlier analytical approximations and independent extrapolated HMC estimates in Fig.~\ref{fig:line_comparison}; the numerical extraction is described in Section~\ref{sec:tension}.

\subsection{An exact sum rule and the order of the transition}\label{sec:sumrule}
A useful thermodynamic identity measures the force exerted by the hard wall in the squared-eigenvalue coordinate. It will relate the central density to the moment $m_2$ and establish the order of the transition. In S2 the moment relation \eqref{eq:s2moment} follows directly from antisymmetry of the kernel. At the S1 hard edge, exchanging the two principal-value integrations is no longer justified and leaves a local contribution proportional to $\rho(0)^2$. Integrating \eqref{eq:saddle} against $\rhosq$ cancels the smooth odd part of $\coth[(u-u')/2]$ but leaves the hard-edge contribution of $2/(u-u')$. Writing $\rhosq(u)=\rho(0)/\sqrt{2\sigma_r u}$ plus a bounded remainder, the regular self-term and mixed terms cancel by finite Hilbert-transform duality on $L^p,L^{p/(p-1)}$ ($1<p<2$). For the finite Hilbert transform
\begin{equation}
\mathcal H[\rhosq](u)=\PV\int_0^{u_+}\frac{\rhosq(x)\dd{x}}{u-x},
\end{equation}
the singular self-term is
\begin{equation}
\int_0^{u_+}\frac{\mathcal H[u^{-1/2}](u)}{\sqrt u}\dd{u}=2\int_0^1\frac{\dd{x}}x\log\frac{1+x}{1-x}=\frac{\pi^2}{2}.
\end{equation}
Thus
\begin{equation}
\int_0^{u_+}\rhosq\,\mathcal H[\rhosq]\dd{u}=\frac{\pi^2\rho(0)^2}{4\sigma_r}.
\end{equation}
 With $\langle u\rangle=\int u\dd\rhosq$, we obtain, in
S1 and S2 and for either sign of $g_4$, the exact sum rule
\begin{equation}\label{eq:sumrule}
2g_4\,m_2=g_2-\mu_r+\frac{\pi^2}{2}\,\rho(0)^2,\qquad\text{equivalently}\qquad
\langle u\rangle=u_0+\frac{\pi^2t}{2\sigma_r}\,\rho(0)^2 .
\end{equation}
Physically, the last term is the pressure of the squared-eigenvalue gas on the wall at $u=0$, and \eqref{eq:sumrule} is the
force balance. In S2, $\rho(0)=0$ gives back \eqref{eq:s2moment}; at $g_4=0$ the sum rule fixes
$\rho(0)^2=-2(g_2-\mu_r)/\pi^2$; and as $\sigma_r\to0$ it holds for the symmetric one-cut solution of the quartic model.

Define the free-energy excess $\Delta F=F_{\mathrm{S1}}-F_{\mathrm{S2,cont}}$, where the second branch is analytically continued below the transition.
There is also a large-deviation interpretation of this excess. Consider an auxiliary $n$-particle Chern--Simons gas on the full real line with measure proportional to
\begin{equation}
\exp\left[-\frac{n}{2t}\sum_i(u_i-u_0)^2\right]\prod_{i<j}\left|2\sinh\frac{u_i-u_j}{2}\right|^2.
\end{equation}
Its constrained-to-unconstrained partition-function ratio is the probability that every $u_i\ge0$. The planar variational principle and the factor of one half in the even-density reduction give
\begin{equation}
\Delta F=-\lim_{n\to\infty}\frac{1}{2n^2}\log\mathbb P(\min_i u_i\ge0).
\end{equation}
Here the excess is set to zero in S2. The relation is planar, with $n$ the auxiliary ensemble size rather than the physical matrix size $N$. Under the transformation in \eqref{eq:sw_mapping} the Jacobian and the separable factors from the hyperbolic Vandermonde combine to give exactly the Stieltjes--Wigert ensemble with weight $\exp[-n(\log v)^2/(2t)]$ on $v>0$. Thus $2\Delta F$ gives its leading large-deviation rate for pushing the minimum above $z$, with the normalisation corresponding to speed $n^2$ \cite{SantilliTierz,EichelsbacherSommerauerStolz2011,BorotEynardMajumdarNadal2011}.
Returning to the transition, since $\partial_2F=-m_2$ by \eqref{eq:dF0}, the sum rule gives the free energy across the line.
With \eqref{eq:slope} the last term of \eqref{eq:sumrule} is quadratic in $g_2^*-g_2$, and integrating once in $g_2$,
\begin{equation}\label{eq:third}
\langle u\rangle_{\rm S1}-u_0=\frac{\sqrt{1-e^{-t}}}{4g_4}\,(g_2-g_2^*)^2+\dots,\qquad
\Delta F=\frac{\sqrt{1-e^{-t}}}{24\,\sigma_rg_4}\,(g_2^*-g_2)^3+\dots,
\end{equation}
so the transition is of \emph{third order at every point of the line}, with the jump (S1 minus S2) $\Delta\,\partial_2^3 F=-\sqrt{1-e^{-t}}/(4\sigma_rg_4)\neq0$. Third-order transitions are generic when a hard wall meets the eigenvalue density
\cite{GrossWitten1980,Wadia1980,MajumdarSchehr2014,CundenFacchiLigaboVivo2019}; here the coefficient is exact along the
whole line. In the Stieltjes--Wigert variables this also yields the small-displacement rate
\begin{equation}\label{eq:sw_cubic}
 2\Delta F=\frac{\sqrt{1-e^{-t}}}{12t^2}\left(\log\frac{z}{z_c}\right)^3+O\!\left(\left(\log\frac{z}{z_c}\right)^4\right),\qquad z\downarrow z_c.
\end{equation}
Inside the phases the solution is analytic: the left side of the normalisation \eqref{eq:norm} has the derivative $\epsilon_+/4$ with respect to $u_+$, and $\epsilon_+>0$ in S1 for $g_4>0$, so $u_+$ and $F$ are real-analytic inside S1 (and the analogous quantities inside S2). The density is real-analytic at interior support points, with moving soft edges treated separately.
The changes in the number of maxima within S1 (Section~\ref{sec:shape}) are not phase transitions at $N=\infty$, consistent with the absence of
thermodynamic signals at the corresponding features in the simulations.

\subsection{Closed planar free energy}\label{sec:closed-planar-free-energy}\label{app:freeenergy}
We now give the planar free energy $F$ for $g_4>0$ in closed form, with the additive normalisation of the functional \eqref{eq:Fmu}.

\paragraph{S2 (two-cut) phase.}
Away from the wall the S2 problem is the Chern--Simons problem, whose planar (Stieltjes--Wigert) free energy gives
\begin{align}
F_{\mathrm{S2}}(g_2,g_4,\mu_r,\sigma_r)
&=-\frac{(g_2-\mu_r)^2}{4g_4}+\frac12\log(2\sigma_r)+F_{\mathrm{CS}}(t),\\
F_{\mathrm{CS}}(t)
&=-\frac{t}{12}+\frac{\zeta(2)}{2t}
-\frac{\zeta(3)-\operatorname{Li}_3(e^{-t})}{2t^2}.
\end{align}
Here $\zeta(\cdot)$ is the Riemann zeta function, $\operatorname{Li}_j$ the polylogarithm of order $j$, and $F_{\mathrm{CS}}$ denotes the centred Chern--Simons contribution in our normalisation. The expression is valid for $g_2\ge g_2^*$, with the transition given by \eqref{eq:line}. Its $g_2$ derivative is minus the moment in \eqref{eq:s2moment}.

\paragraph{S1 (one-cut) phase: the endpoint equation.}
For the closed free energy, use the hard-edge weight $w_e(t,u_+)=1-\frac2t\log\cosh\frac{u_+}{4}$. The quantity $w_e = \epsilon_-(1-e^{-w})/2$ is precisely the integrated weight of the hard-edge term in \eqref{eq:s1}. For positive $t$ in S1 it is a probability fraction; in the negative-quartic continuation the other term has negative weight and $w_e$ is not a probability fraction. In terms of $u_+$ the normalisation \eqref{eq:norm} becomes the elementary endpoint equation
\begin{equation}
\mathcal E(t,u_+)\equiv1+w_e\coth\frac{u_+}{4}-\frac{u_+}{2t}=\gamma_r,
\label{eq:planar-endpoint-z}
\end{equation}
which has a unique solution $u_+(g_2,t)$ in $0<u_+<u_+^*(t)=4\operatorname{arccosh}(e^{t/2})$ in the interior of S1 at fixed curvature spectrum. At the transition $u_+=u_+^*$ and $w_e(t,u_+^*)=0$. The hard-edge coefficient and the central density are
\begin{equation}
\epsilon_-=\left(1+\coth\frac{u_+}{4}\right)w_e,\qquad
\rho(0)^2=\frac{\sigma_r}{2\pi^2}\epsilon_-^2\left(1-e^{-u_+}\right)
=\frac{2\sigma_r}{\pi^2}w_e^2\coth\frac{u_+}{4}.
\end{equation}

\paragraph{S1 (one-cut) phase: the free energy.}
The sum rule and the thermodynamic derivative give
\begin{equation}\label{eq:dDeltaF}
\partial_2\Delta F
=-\frac{\pi^2\rho(0)^2}{4g_4}.
\end{equation}
Integrating from the transition yields the closed form in terms of the polylogarithmic primitive $\widetilde F$:
\begin{equation}
F_{\mathrm{S1}}=F_{\mathrm{S2,cont}}
+\underbrace{\widetilde F(t,u_+^*)-\widetilde F(t,u_+(g_2,t))}_{\Delta F}.
\label{eq:planar-S1-closed}
\end{equation}
Both free energies are evaluated at the same couplings. The only implicit quantity is the root $u_+(g_2,t)$ of \eqref{eq:planar-endpoint-z}.

The difference of the two free energies follows by integrating the sum rule in $g_2$ and changing variables to $u_+$. At fixed $t$, set $a=u_+/4$ and $b=-2\log\cosh a$. Then
\begin{align}
c={}&2\log(\tanh a)\,b^2
+2b\operatorname{Li}_2(\operatorname{sech}^2a)
-2\operatorname{Li}_3(\operatorname{sech}^2a)+2\zeta(3),\\
\widetilde F(t,u_+)={}&-\frac{tw_e^3}{4}\coth^2a
+\frac14\biggl\{
2\log\sinh a
-\frac{2\operatorname{Li}_2(\tanh^2a)+b^2}{t}
+\frac{c-b^3/3}{t^2}
\biggr\}.
\label{eq:planar-P-def}
\end{align}
At fixed $t>0$ in S1 its derivative, $\partial_{u_+}\widetilde F=\frac12w_e^2\coth a\,[1+tw_e/(4\sinh^2a)]$, is positive.

\paragraph{Planar specific heat.}
Introduce $Z_N(\beta)=\int\dd\Phi\,e^{-\beta S_N}$ and $C_N=N^{-2}\partial_{\beta}^2\log Z_N|_{\beta=1}$. Rescaling $\Phi\to\Phi/\sqrt{\beta}$ preserves the quadratic terms, including curvature, and sends $g_4\to g_4/\beta$, so that $\log Z_N(\beta)=-\frac{N^2}{2}\log\beta+\log Z_N|_{g_4\to g_4/\beta}$. This gives $C_N=\frac12-\partial_4(g_4^2m_{4,N})$. We define the planar response $C_\infty$ by differentiating the planar free energy (equal to $\lim_{N\to\infty}C_N$ if differentiation and the limit commute):
\begin{equation}
C_\infty=\frac12-\partial_4(g_4^2m_4)
=\frac12-t^2\frac{\partial^2F}{\partial t^2}\bigg|_{g_2,\mu_r,\sigma_r},
\end{equation}
where the derivative is taken at fixed $g_2$, $\mu_r$ and $\sigma_r$ (so that $\sigma_r$ is fixed and $g_4=\sigma_r^2/t$). The mass-dependent term of
$F_{\mathrm{S2}}$ is linear in $t$ and drops out. In S2,
\begin{equation}
C_\infty^{\mathrm{S2}}(t)
=\frac12+\frac12\log(1-e^{-t})
-\frac{\zeta(2)+2\operatorname{Li}_2(e^{-t})}{t}
+\frac{3[\zeta(3)-\operatorname{Li}_3(e^{-t})]}{t^2}.
\label{eq:planar-CS2}
\end{equation}
In S1 the derivative of \eqref{eq:planar-S1-closed} includes the implicit endpoint response. \paragraph{Checks.} At sampled couplings in both phases the closed form agrees with direct density quadrature of the variational energy; the derivatives in $g_2$ and $g_4$ reproduce $m_2$ and $m_4$ integrated from \eqref{eq:s2} and \eqref{eq:s1}. Numerical second derivatives of $F$ agree with the specific heat obtained from the moment response; near the boundary the free-energy difference reproduces the cubic expansion \eqref{eq:third}.

\section{Eigenvalue condensation and density morphology}\label{sec:shape}

\begin{figure}[!t]
\centering\includegraphics[width=0.88\textwidth]{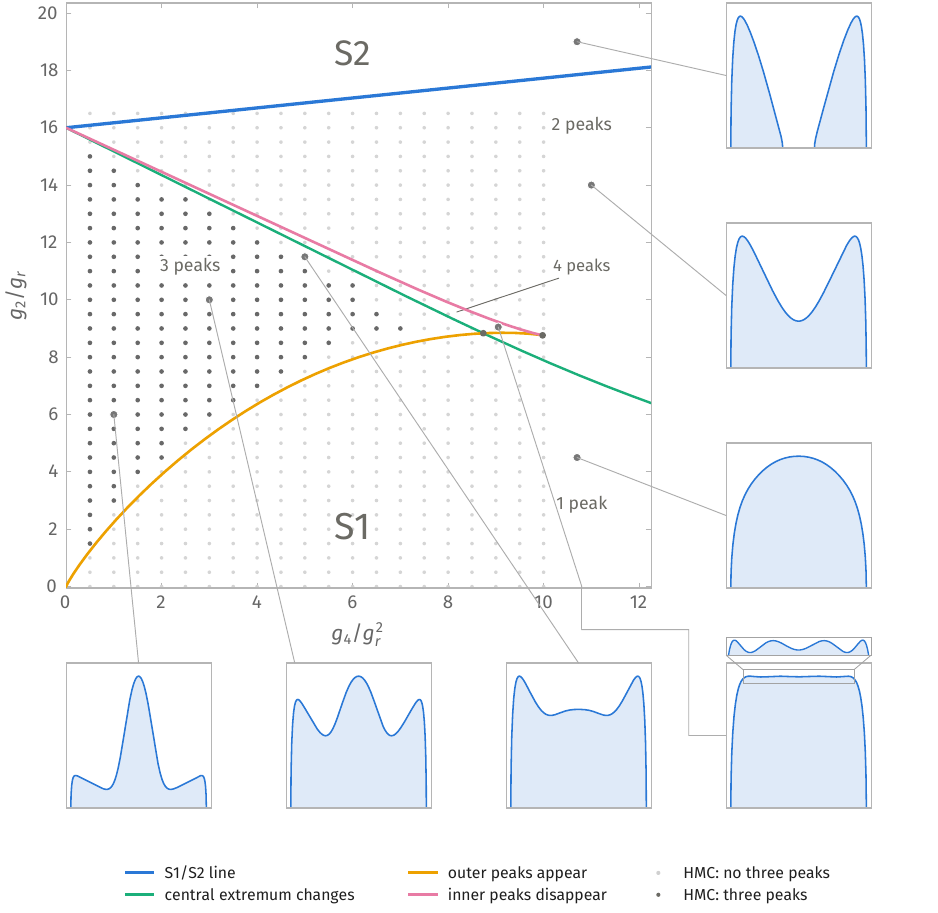}
\caption{Density morphology within S1. Blue: S1/S2 line; green: central-extremum boundary \eqref{eq:peak}; orange and pink: stationary-inflection folds on which outer peaks appear and inner peaks disappear; dots: three-peak closure and four-peak cusp. Insets: exact densities $\rho(\lambda)$ at the linked couplings, each on its own scale; the four-peak inset adds a vertically magnified view of the central plateau. Grey dots: $N=60$ HMC scan, dark where three peaks are detected and light where not.}\label{fig:phase}
\end{figure}

\subsection{Core and condensate}\label{sec:core}
For fixed $r_{\min}<g_2<r_{\max}$ the form $\tr(E\Phi^2)$ of \eqref{eq:kontsevich} is indefinite, and as $g_4\to0^+$ the unstable directions are
held only by the quartic term. The density then separates into a narrow central core and a broad peripheral condensate, as illustrated most prominently by the bottom-left density inset of Fig.~\ref{fig:phase} at $g_4=g_r^2$, $g_2=6g_r$. The $\epsilon_-$ term of \eqref{eq:s1} is a core of width $O(\sigma_r^{-1/2})$ around $\lambda=0$, which carries
the fraction $w_e$
\begin{equation}\label{eq:W}
w_e=\frac{\epsilon_-}2\Big(1-e^{-u_+/2}\Big)=\frac{r_{\max}-g_2}{2\sigma_r}+\frac{\log2}{t}+O\big(e^{-u_+/2}\big)
\end{equation}
of the eigenvalues; this follows from $\log\frac{2}{1+e^{-u_+/2}}=\log2+O(e^{-u_+/2})$. The $1/t$ term is a condensate with the flat density
$1/(2t)$ in $u$, i.e.\ $\rho(\lambda)\propto|\lambda|$, out to $\lambda_+^2\sim (g_2-r_{\min})/(2g_4)$.

Its quantiles reproduce the classical levels (with the exact ladder mass compensation), indexed by $n=1,\ldots,M$ with $M$ the number of activated levels:
\begin{equation}\label{eq:levels}
 u_n=u_0+t-2tn/N,\qquad \lambda_n^2=(g_2-r_{\min}-2\sigma_r n/N)/(2g_4).
\end{equation}
These levels follow from an explicit classical minimisation that requires no diagonal ansatz. Since every positive semidefinite matrix is the square of a Hermitian matrix, completing the square gives
\begin{equation}
\frac{S_N}{N}=g_4\tr\left(\Phi^2+\frac{E}{2g_4}\right)^2-\frac{\tr E^2}{4g_4},\qquad
\Phi^2_{\rm cl}=\frac{(-E)_+}{2g_4},
\end{equation}
where the positive part is defined spectrally. This follows by orthogonal projection onto the positive semidefinite cone in the Hilbert--Schmidt norm induced by $\tr A^2$. The number of strictly negative external levels counts occupied classical squared eigenvalues. The classical configurations $\Psi_R$ and $\Psi_R^\pm$ of Ref.~\cite{PBT25} occupy the $M$ activated levels, with equal or alternating signs respectively, and vanish elsewhere. At $M\simeq N(g_2-r_{\min})/(2\sigma_r)$ the planar core replaces the degenerate zero sector with a smooth density. This decomposition concerns spectral weights in the planar limit followed by small positive $g_4$; it leaves quantum eigenvectors and spatial ordering undetermined. The core has a finite characteristic scale in $\lambda$, whereas the condensate extends to $O(g_4^{-1/2})$, so in $x=\lambda/\lambda_+$ the core collapses to an atom; at $g_2=8g_r$, for instance, the weak limiting density is $\frac12\delta(x)+\frac12|x|$ on $[-1,1]$. These are two scales of the same one-cut solution. Finite-$N$ simulations indicate eigenvalue trapping near the classical levels at small $g_4$; the detailed analysis of these multi-peak histograms is deferred to a companion paper.

\subsection{Number of peaks}
In S2 the density has exactly two maxima. In S1 it has at most four, or at most three when the origin is a maximum; the global analytical bounds are proved in Appendix~\ref{app:peaks}. The central quadratic curvature is negative exactly when
\begin{equation}\label{eq:peak}
t-2\log\cosh\frac{u_+}4>4\tanh\frac{u_+}4\,\tanh\frac{u_+}2 .
\end{equation}
At equality the origin remains a strict, quartically flat maximum. The competition of the core and condensate, amplified by the Jacobian $2\sigma_r|\lambda|$ between $u$ and $\lambda$, explains why even a single radial interval can have several maxima in the original variable (Fig.~\ref{fig:phase}, bottom density insets). For example, at fixed $g_4=5g_r^2$, increasing $g_2$ can create peripheral maxima while a central maximum persists, then remove the central maximum before the actual gap opens. The right-hand insets of Fig.~\ref{fig:phase} distinguish the one- and two-peak S1 profiles from the gapped S2 profile. In $u$ the support remains a single interval throughout; its hard edge becomes soft at the S1/S2 boundary, where the central density in $\lambda$ vanishes (Fig.~\ref{fig:thermodynamics}). The additional maxima in S1 arise through stationary inflections of the exact density, without new cuts or thermodynamic phase transitions.

The exact central-extremum boundary \eqref{eq:peak} lies well above the leading-order estimate $g_2=8g_r-2\sqrt{g_4}$ for the central peak in Ref.~\cite{PBT25}, eqs.~(7.24)--(7.25), which gives $g_4\le16g_r^2$ for $g_2\ge0$: at $g_4=5g_r^2$ it lies at $g_2/g_r\simeq11.87$ rather than $3.53$. Just above it in $g_2$ the inner peaks are extremely shallow: at $(g_4,g_2)=(5g_r^2,12g_r)$ their height exceeds $\rho(0)$ by only $0.12\%$, as follows directly from \eqref{eq:s1}.

Figure~\ref{fig:phase} shows the numerically tracked fold branches: the three-peak region closes at $(g_4/g_r^2,g_2/g_r)\simeq(8.737,8.834)$, and the four-peak region at a cusp near $(9.978,8.761)$. The latter is about $2\%$ below the weak-curvature convergence boundary $32/\pi$. Neither uniqueness of this cusp nor a general relation between the morphology and convergence boundaries is established. The fold equations, peak-count proofs and limiting behaviour are discussed in Appendix~\ref{app:peaks}.

The $N=60$ HMC scan (Fig.~\ref{fig:phase}) uses symmetrised pooled histograms, Gaussian smoothing of width three bins and a $1.2\%$ relative prominence and dip-depth criterion to detect a central maximum with a resolved pair of peripheral maxima. All 176 detections among 740 points lie in the exact three-peak region (176 of the 209 sampled points inside it). Detecting four peaks is harder because their small contrast can be masked by finite-$N$ oscillations and statistical fluctuations.

\subsection{Central density near the transition: \texorpdfstring{$a_2$}{a2}}
In Ref.~\cite{PBT25} the transition was located by a quadratic fit to the central density. We write $\rho(0)=-a_1\cdot(\gamma+\sum_{n\ge2}a_n\cdot\gamma^n)$ (see \eqref{eq:slope}), with $a_1=\#\gamma$ and $a_n=\#\gamma^n/\#\gamma$ ($n\ge2$) in the notation of that reference. Thus $a_1$ is the linear amplitude and $a_n$ ($n\ge2$) are dimensionless relative Taylor coefficients. Writing $w^*=2\operatorname{arccosh}(e^{t/2})$ for the critical half-width, implicit differentiation of \eqref{eq:norm} at $\epsilon_-=0$ gives $w'=t/(2\sigma_r)$, $\epsilon_-'=-1/[\sigma_r(1+e^{-w^*})]$, and $\rho(0)''/\rho(0)'=t/(4\sigma_r\sinh w^*)$, where primes are $g_2$ derivatives.

Consequently,
\begin{equation}\label{eq:gamma_ratio_exact}
 a_2=\frac{g_2^*}{2}\frac{\rho(0)''}{\rho(0)'}
 =\frac{g_2^*t}{8\sigma_r\sinh w^*},
\end{equation}
with the derivatives taken on the S1 side. The linear amplitude is $a_1=-g_2^*\rho(0)'$, given by \eqref{eq:slope}. For the ladder at small $g_4$, $e^{-w^*}\sim e^{-t}/4$ and the ratio vanishes exponentially, whereas for $t\to0$ it approaches the pure-quartic value $1/8$. The exact ratio (Fig.~\ref{fig:gamma}) is $0.0325$ at $g_4=25g_r^2$ and $2.5\times10^{-11}$ at $g_4=2.5g_r^2$. This explains the near-linearity of the planar central density at small $g_4$ and the qualitative trend of Fig.~11 of Ref.~\cite{PBT25}. The window in which the Taylor expansion resolves these exponentially small coefficients shrinks accordingly, which accounts for the quantitative differences with finite-window fits (Section~\ref{sec:windowbias}).

\section{Metastability, 2D gravity and the curvature-induced gap}\label{sec:negative}

The equilibrium S1/S2 line terminates at the upper spectral edge $r_{\max}$. The continued inner-well saddle instead becomes critical at the lower edge $r_{\min}$ as $g_4\to0^-$. The resulting gap of width $2\sigma_r$ (Fig.~\ref{fig:intro_overview}) distinguishes curvature from a mere mass shift. We now derive this second boundary and its critical behaviour.

\subsection{Continuation of the inner-well saddle}
The angular integral \eqref{eq:hciz} does not involve $g_4$, and the eigenvalue action in \eqref{eq:Seff} and the saddle equation \eqref{eq:saddle} are affine in $g_4$ (using $1/t$ and $u_0/t$). They therefore admit continuation to $g_4<0$. As for the quartic model \cite{BIPZ1978}, $Z_N$ itself diverges and ``the
model at $g_4<0$'' means the continuation of the planar series, i.e.\ the saddle confined to the inner well. S2 does not
continue: $\cosh\frac w2=e^{t/2}<1$ makes its width imaginary. S1 continues through \eqref{eq:s1}--\eqref{eq:norm} with
$1/t<0$, but only for $g_2<r_{\min}$. Indeed, the normalisation \eqref{eq:norm} requires $\epsilon_->2$ since its second term is negative and $0<1-e^{-w}<1$. Moreover $\epsilon_-<\gamma_r=(r_{\max}-g_2)/\sigma_r$ for $1/t<0$, hence $\gamma_r>2$.

Although unbounded below, the functional remains strictly convex on probability measures. The S1 solution with $\epsilon_+>0$ minimises the problem confined to $u\le M$ for any wall $u_+\le M\le u^*$, where $u^*$ is the first exterior point at which the effective potential returns to its support value; beyond it, moving an arbitrarily small fraction of the measure far enough lowers the energy. By metastability we mean this restricted inner-well equilibrium, continued to the point at which the single-eigenvalue barrier disappears; it does not imply a finite-$N$ lifetime.

\subsection{The two-dimensional-gravity line}
\begin{figure}[!t]
\centering\includegraphics[width=\textwidth]{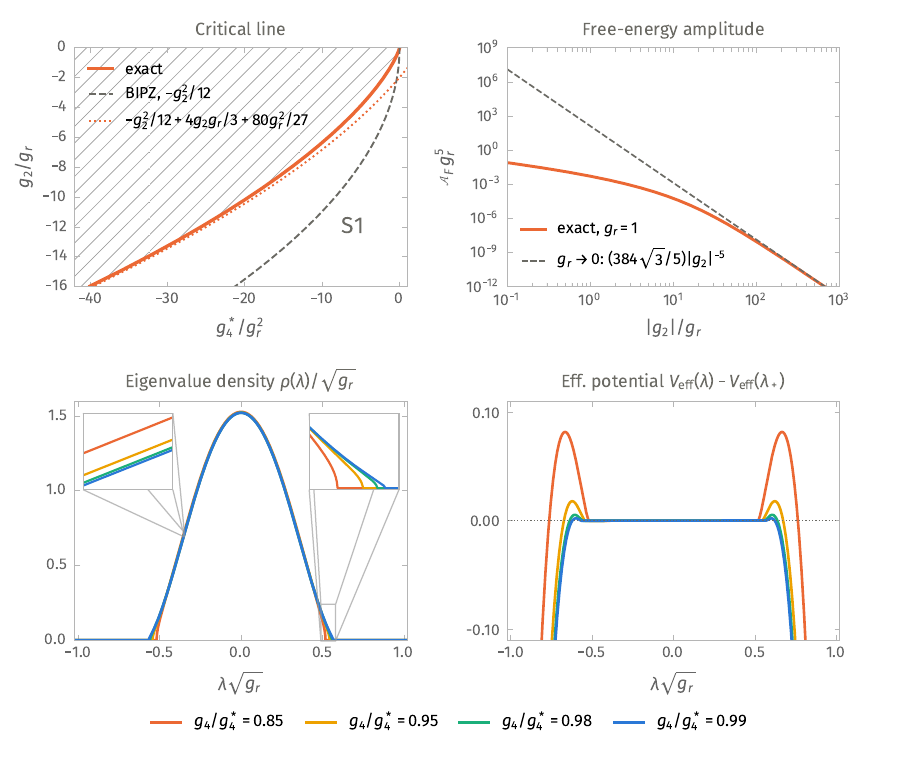}
\caption{Metastable S1 at negative quartic coupling. Top left: two-dimensional-gravity line \eqref{eq:critline} (orange), its BIPZ limit $g_4=-g_2^2/12$ (dashed) and the expansion \eqref{eq:bipz} (dotted); hatching: no inner-well saddle. Top right: amplitude $\mathcal A_F$ of the planar singularity \eqref{eq:Fsing} and its $g_r\to0$ limit $(384\sqrt3/5)|g_2|^{-5}$ (dashed). Bottom, at $g_2=-4g_r$ and $g_4/g_4^*=0.85,0.95,0.98,0.99$: density with flank and edge enlargements (left), and effective potential $V_{\rm eff}(\lambda)-V_{\rm eff}(\lambda_+)$ obtained by integrating the exterior force in $u$ (right). The barrier collapses as $g_4/g_4^*\to1^-$; Appendix~\ref{app:barrier} gives its leading-order asymptote.}\label{fig:negative}\label{fig:barrier}
\end{figure}

For $1/t<0$ the hard edge stays open and positivity is lost first at the soft edge, when $\epsilon_+=0$.
Set $\Wexp=\sqrt{|\Uexp_+-\Uexp|/(\Uexp-1)}$. Inside the support ($0<u<u_+$), the ratio of the arccosine to the square-root factor in \eqref{eq:s1} is
\begin{equation}
\frac{\arctan\Wexp-\arctan(\Wexp/\sqrt{\Uexp_+})}{\Wexp/\sqrt{\Uexp_+}}
=\sqrt{\Uexp_+}\int_{1/\sqrt{\Uexp_+}}^1\frac{\dd{x}}{1+\Wexp^2x^2},
\end{equation}
which increases strictly from zero to $\sqrt{\Uexp_+}-1$ as $u$ increases from $0$ to $u_+$. Thus for negative $t$ the density is nonnegative precisely when $\epsilon_-+2(\sqrt{\Uexp_+}-1)/t\ge0$, equivalently $\epsilon_+\ge0$. At fixed $t<0$, writing $x=\tanh(u_+/4)$, the endpoint derivative $\mathcal E_x=\partial_x\mathcal E(t,4\operatorname{artanh}x)$ is
\begin{equation}
\mathcal E_x=-\frac{1+\mathcal D(x)/t}{x^2},\qquad \mathcal D(x)=\frac{4x^2}{1-x^2}+\log(1-x^2).
\end{equation}
 Since $\mathcal D$ increases from zero to infinity, the endpoint equation has a unique fold; only the smaller-$x$ branch satisfies positivity. Since $\epsilon_+$ is proportional
to the derivative of the normalisation \eqref{eq:norm} with respect to $u_+$, two roots of \eqref{eq:norm} merge there and $u_+$
has a square-root branch point. Eliminating the edge coefficient gives the gravity critical line (for $g_4<0$ the stars denote the metastability boundary, rather than the S1/S2 line), parametrised by $u_+>0$,
\begin{equation}\label{eq:critline}
\begin{gathered}
g_4^*=-\frac{\sigma_r^2}{\mathcal D},\qquad
g_2^*=r_{\max}-\frac{2\sigma_r}{\mathcal D}\left(e^{u_+/2}-1+\log\frac{2}{1+e^{-u_+/2}}\right),\\
\mathcal D=4\sinh^2\frac{u_+}{4}-2\log\cosh\frac{u_+}{4}.
\end{gathered}
\end{equation}
The line is shown in Figs.~\ref{fig:intro_overview} and \ref{fig:negative} (top left). For $\mu_r=\sigma_r=8g_r$, as $g_r\to0$,
\begin{equation}\label{eq:bipz}
g_4^*=-\frac{g_2^2}{12}+\frac43\,g_2g_r+\frac{80}{27}\,g_r^2+O\big(g_r^4/g_2^2\big),
\end{equation}
which reduces to the BIPZ value $g_4=-g_2^2/12$ \cite{BIPZ1978}. The curvature considerably widens the metastability window (Fig.~\ref{fig:negative}, top left). At the other end the line reaches the origin in the coupling plane
non-analytically,
\begin{equation}
-\frac{g_2}{g_r}\simeq\frac{|g_4|}{4g_r^2}\biggl[\log\frac{64g_r^2}{|g_4|}+1-\log2\biggr].
\end{equation}
 At $g_2=-4g_r$, numerical minimisation of the finite-$N$ eigenvalue action stays near the planar quantiles below $|g_4^*|$ and runs away above it; the continued Grosse--Hock--Wulkenhaar solution likewise has a fold at \eqref{eq:critline} within numerical accuracy. Analytic equivalence to the negative-coupling criticality of Refs.~\cite{BranahlHock2021,BranahlHockWulkenhaar2021} and finite-$N$ saddle existence remain open.

\subsection{The critical behaviour}\label{sec:critical}
At $\epsilon_+=0$ the soft edge becomes $\rho\propto(\lambda_+-\lambda)^{3/2}$, and the planar free
energy has the singular part
\begin{equation}\label{eq:Fsing}
F_{\rm sing}=\mathcal A_F(g_2,\mu_r,\sigma_r)\,(g_4-g_4^*)^{5/2}+\dots,
\end{equation}
so the planar string susceptibility exponent is $\gamma_{\rm str}=-\frac12$, as in pure two-dimensional gravity \cite{DiFrancescoGinspargZinnJustin1995}. The amplitude is given explicitly in Appendix~\ref{app:critical-amplitude}. At the endpoint fold both the derivative of the free-energy primitive and the derivative of $\rho(0)^2$ vanish; the would-be $3/2$ singularity cancels, leaving the $5/2$ term. In the pure-quartic limit, $\sigma_r\to0$ at fixed $g_2-\mu_r=-1$, $\mathcal A_F\to384\sqrt3/5$.

The barrier that protects the metastable saddle closes at the line: $\epsilon_+\propto(1-g_4/g_4^*)^{1/2}$, and the barrier height
vanishes as $(1-g_4/g_4^*)^{5/4}$. The prefactor is derived in Appendix~\ref{app:barrier}. The same barrier exponent occurs in Dyson Brownian motion in a cubic potential \cite{FyodorovLeDoussalOssipov2026}. To show that the barrier has a single maximum, note that for $u>u_+$ the same real coordinate $\Wexp$ gives the exterior force (minus the first-variation gradient in $u$),
\begin{equation}
 f_{\rm ext}(u)=-\frac12\widetilde V_{\rm eff}'(u)=-\frac{\epsilon_-\Wexp}{2\sqrt{\Uexp_+}}-\frac{\operatorname{artanh}\Wexp-\operatorname{artanh}(\Wexp/\sqrt{\Uexp_+})}{t}.
\end{equation}
Its ratio to $\Wexp$ strictly increases for $t<0$, so the force changes sign only once, from negative to positive.

In the signed coordinate the single-eigenvalue effective potential, the first variation of \eqref{eq:Fsplit} at the even saddle, is $V_{\rm eff}(\lambda)=\frac12\widetilde V_{\rm eff}(2\sigma_r\lambda^2)$ up to a constant; it is even and flat on the support. Figure~\ref{fig:barrier} shows it at $g_2=-4g_r$: as the critical coupling is approached, the exterior maximum moves towards the outer support edge and the barrier collapses.

The planar exponents suggest the pure-gravity scaling variable $N^{4/5}(g_4-g_4^*)$ and a Painlev\'e~I limit \cite{BrezinKazakov1990,DouglasShenker1990,GrossMigdal1990}. Related double-scaling limits have been studied in Dirac ensembles \cite{HessamKhalkhaliPagliaroli2023}. The double-scaling limit of our model itself remains conjectural.

\subsection{The gap between the lines}\label{sec:gap}
The two critical lines do not meet (Fig.~\ref{fig:intro_overview}). They end at the two edges of the spectrum of the quadratic form
of \eqref{eq:kontsevich}, $E_i\in[r_{\min}-g_2,r_{\max}-g_2]$ in the planar limit: the two-dimensional-gravity line at $g_2=r_{\min}$, where the form stops
being positive, and the S1/S2 line at $g_2=r_{\max}$, where it becomes negative definite. In the pure quartic model $E\propto
\one$ and the two endpoints coincide; the gap is $2\sigma_r$. For the arithmetic spectrum both endpoints are expressed through the limiting extreme eigenvalues of $-g_rR$, which $\Rosc$ shares; for a general non-arithmetic spectrum the negative-coupling continuation is not established. In the gap the form is indefinite, and as
$g_4\to0^+$ the density is the core and condensate of Section~\ref{sec:core}: the classical counterpart of the condensate is a Thomas--Fermi profile in
the oscillator index (related to the squared radius on the noncommutative plane), occupying the fraction $(g_2-r_{\min})/(2\sigma_r)$ of the levels. The segment
$\{g_4=0,\,r_{\min}<g_2<r_{\max}\}$ is a line of singularity, since the condensate's classical energy gives $F\sim-1/g_4$; the
two critical branches therefore do not meet at a common multicritical point for $\sigma_r>0$.

\section{What perturbation theory reveals about the exact transition line}\label{sec:series}

\begin{figure}[!t]
\centering\includegraphics[width=\textwidth]{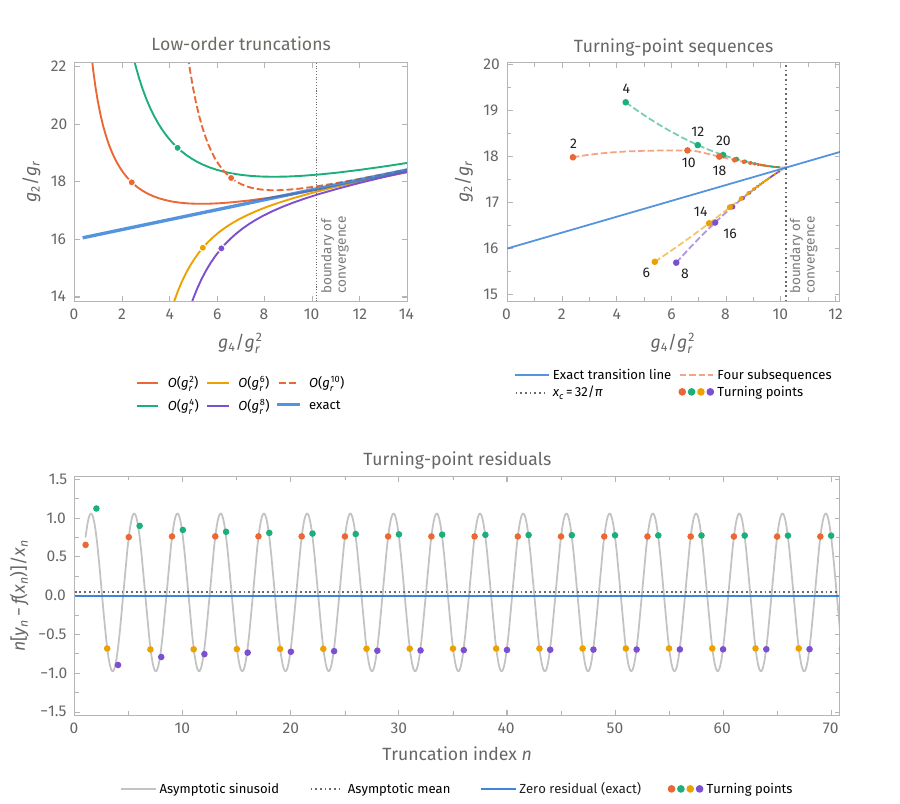}
\caption{Turning points of the weak-curvature truncations. Top left: truncations through $O(g_r^{10})$ with their curvature maxima (dots) and the exact line (blue). Top right: turning points $(x_n,y_n)$ through $O(g_r^{322})$, coloured by $n\equiv1,2,3,0\pmod4$ (orange, green, gold, purple) and labelled by the order $2n$ up to 20; dashed splines follow the four subsequences, which converge to the convergence boundary (dotted, $x_c=32/\pi$) rather than to the endpoint. Bottom: scaled ordinate residuals $n[y_n-f(x_n)]/x_n$ for $1\le n\le70$, with the parameter-free sinusoid \eqref{eq:turning_sinusoid} (grey) and its mean $p/4$, $p=f'(x_c)$ (dotted). Coefficients are generated from the exact expression.}\label{fig:turning_high}
\end{figure}

For comparison with Ref.~\cite{PBT25} we specialise to the ladder, $\mu_r=\sigma_r=8g_r$. In $\epsilon=4g_r/\sqrt{g_4}$ the exact line has the expansion
\begin{equation}\label{eq:lineseries}
\frac{g_2^*}{2\sqrt{g_4}}=1+\epsilon+\frac{\epsilon^2}{3}+\frac{\epsilon^4}{30}-\frac{\epsilon^6}{42}-\frac{\epsilon^8}{360}+\frac{19\epsilon^{10}}{3960}
+\dots,
\end{equation}
which reproduces eq.~(4.26) of Ref.~\cite{PBT25}, and with it the perturbative line (4.23) there; the pattern of
coefficients conjectured in eq.~(A.2) of that paper fails at $\epsilon^8$. The function
$\operatorname{arccosh}(e^{32g_r^2/g_4})$ has square-root branch points where $e^{32g_r^2/g_4}=-1$, the nearest at
$32g_r^2/g_4=\pm i\pi$. The expansion of $g_2^*$ in powers of $g_r$ therefore converges absolutely for physical $g_4/g_r^2\ge32/\pi\approx10.19$, where it sums to \eqref{eq:line}, and diverges for $g_4/g_r^2<32/\pi$, where increasing the truncation order does not recover the exact line. The coefficients of $\epsilon^{2n}$ have leading oscillation $\propto (2/\pi)^n n^{-3/2}\sin(n\pi/2)$, with the even subsequence starting one power of $1/n$ lower. This coefficient asymptotics is an application of standard singularity analysis \cite{FlajoletOdlyzko1990}. The four-order oscillation explains the alternating pairs of turning-point ordinates in the upper left panel of Fig.~\ref{fig:turning_high}.

To examine the turning-point prescription of Ref.~\cite{PBT25}, temporarily write $x=g_4/g_r^2$ and $f(x)=g_2^*/g_r$, and denote its truncation through $O(g_r^{2n})$ by $f_n$. Set $x_c=32/\pi$ and denote a selected turning point by $(x_n,y_n)$ with $y_n=f_n(x_n)$. The selection depends on the relative scaling of the two axes; throughout we use the dimensionless axes just specified. The turning points are maxima of the unsigned Euclidean curvature
\begin{equation}\label{eq:turning_curvature}
 \kappa_n(x)=\frac{|f_n''(x)|}{[1+f_n'(x)^2]^{3/2}}.
\end{equation}
Low-order ordinates oscillate; high orders approach the convergence boundary, not the physical endpoint (upper panels of Fig.~\ref{fig:turning_high}).

The slopes at these maxima contain additional information. Set $p=f'(x_c)$ and write the exact line in terms of $z=x_c/x$:
\begin{equation}\label{eq:hz}
h(z)=\frac{\operatorname{arccosh}(e^{\pi z})}{\sqrt{2\pi z}},\qquad f(x)=8+2\sqrt x\,h(z).
\end{equation}
The truncation replaces $h$ by its degree-$n$ Taylor polynomial $h_n$. A contour estimate at the two nearest singularities gives the remainder uniformly in a complex neighbourhood of $z=1$ (hence the bracket can be differentiated by Cauchy estimates),
\begin{equation}\label{eq:turning-remainder}
 h-h_n=z^{n+1}n^{-3/2}\left[\frac{\cos(\pi n/2)-z\sin(\pi n/2)}{\sqrt\pi(1+z^2)}+O(n^{-1})\right].
\end{equation}
At fixed $\vartheta=n\log z-\frac12\log n$, the differentiated analytic remainder gives $f_n'\to s$ and $f_n''/n\to-(s-p)/x_c$, with $s-p=\frac14e^\vartheta\cos(\pi n/2+\pi/4)$ in each residue class. Maximising the limiting curvature $\kappa_n/n\to |s-p|/[x_c(1+s^2)^{3/2}]$ on either side of $p$ gives
\begin{equation}\label{eq:turning_slopes}
 2s^2-3ps-1=0,\qquad s_+s_-=-\frac12,\qquad p=\frac23(s_++s_-).
\end{equation}
The turning-point slopes $s_n=f_n'(x_n)$ tend to $s_+\simeq0.8482$ for $n\equiv0,3\pmod4$ and to $s_-\simeq-0.5895$ for $n\equiv1,2\pmod4$, with $p\simeq0.1724$. For fixed $\varepsilon>0$, $\kappa_n=O(1)$ on $z\le1-\varepsilon$. On $z\ge1+\varepsilon$ the alternating parity tails are geometrically dominated by their last nonzero terms (same sign for even $n$, odd term dominant for odd $n$), giving $\kappa_n=O(n^2z^{2-2n})$. Near $z=1$ the remainder gives $\kappa_n/n\to0$ for $|\vartheta|\to\infty$, so global maxima enter the boundary layer and satisfy
\begin{equation}\label{eq:turning_horizontal}
 x_c-x_n=\frac{x_c}{n}\left[\frac12\log n+\vartheta_\pm+o(1)\right],\qquad \vartheta_\pm=\log(4\sqrt2\,|s_\pm-p|).
\end{equation}
The constants $\vartheta_+\simeq1.341$ and $\vartheta_-\simeq1.461$ explain the horizontal pairing. The relation $n[y_n-f(x_n)]/x_n\simeq p-s_\pm$ gives the ordinate residuals
\begin{equation}\label{eq:turning_sinusoid}
 \frac{n}{x_n}[y_n-f(x_n)]\simeq\frac14\left[p+\sqrt{18p^2+16}\sin\left(\frac{\pi n}{2}-\frac\pi4\right)\right].
\end{equation}
The sinusoid denotes the four integer residue classes (Fig.~\ref{fig:turning_high}). Thus turning points identify the convergence boundary rather than the endpoint, but their paired slopes encode the exact tangent there through \eqref{eq:turning_slopes}. This asymptotic method may be useful when the exact line is unknown, though low-order slope pairs can give errors of $20$--$25\%$ in the tangent; the scaling analysis, inflection-point sequence and generalisation to algebraic singularities will be developed separately. Recovering an endpoint from the tangent requires information about the continuation: here the backward tangent intercept $f(x_c)-x_cf'(x_c)=16.0075$ differs from the exact endpoint $f(0)=16$ only by $-\int_0^{x_c}xf''(x)\,\dd{x}$, because the curve is nearly linear. Note also that the exact endpoint slope is $\log2/4$, unlike the horizontal approach of the earlier ansatz of Ref.~\cite{PBT25}.

\paragraph{The series already contains the endpoint.}
That the truncations diverge below $x_c$ does not mean that the perturbative coefficients carry no information there. Their asymptotic period-four sign pattern suggests the nearest singularities at $z=\pm i$, and for the function $h$ of (\ref{eq:hz}) all singularities lie on the imaginary $z$-axis, at $z=im$ with nonzero integer $m$; without the exact solution this would be an assumption suggested by the sign pattern. The conformal variable (local to this paragraph)
\begin{equation}\label{eq:conformal-w}
\zeta=\frac{z}{1+\sqrt{1+z^2}},\qquad z=\frac{2\zeta}{1-\zeta^2},
\end{equation}
maps the $z$-plane cut along $[i,i\infty)$ and $[-i,-i\infty)$ onto the unit disk, and the whole physical range $x>0$ onto $0<\zeta<1$ \cite{LeGuillouZinnJustin1980}. Because $h$ grows as $\sqrt{\pi z/2}$ for $z\to\infty$, which corresponds to a finite endpoint of the line, we re-expand the bounded function $\mathpzc{H}(\zeta)=\sqrt{1-\zeta^2}\,h(z(\zeta))$. Once the singularity geometry and large-$z$ power have been specified, its Taylor polynomial $\mathpzc{H}_n$ follows from the coefficients of $f_n$ alone. The resummed line and its endpoint are
\begin{equation}\label{eq:resummed}
 f(x)\simeq 8+\frac{2\sqrt{x}\,\mathpzc{H}_n(\zeta)}{\sqrt{1-\zeta^2}},\qquad
 f(0^+)\simeq 8+\frac{8\,\mathpzc{H}_n(1)}{\sqrt{\pi}}.
\end{equation}
Table~\ref{tab:resummation} compares this with the truncations and with Pad\'e approximants in $z$ \cite{BakerGravesMorris1996}. Already at $O(g_r^6)$, the order of the perturbative line of Ref.~\cite{PBT25}, the resummed line is accurate to $0.1\,g_r$ at $g_4=5g_r^2$ and gives the endpoint $15.5\,g_r$. At the orders $O(g_r^8)$ and higher shown in the table, the endpoint is within $0.4\%$ of $16g_r$ and the line is accurate to a few hundredths of $g_r$ down to $g_4=g_r^2$, while the truncations themselves diverge. Pad\'e approximants require no prescribed singularity locations and also continue the line beyond $x_c$, but irregularly at low orders. The conformal map has two limitations of its own: its estimates are nonmonotonic in order, and near $x=0$ it converges slowly because of exponentially small terms at large $z$. With this analytic input, the weak-curvature coefficients already recover the endpoint $16g_r$ to good accuracy; what failed was reading it off from the truncated lines.

\begin{table}[t]
\centering\small
\begin{tabular}{lcccccc}
\toprule
 & \multicolumn{3}{c}{error at $x=5$} & \multicolumn{2}{c}{resummed, error at} & resummed \\
\cmidrule(lr){2-4}\cmidrule(lr){5-6}
order & truncation & Pad\'e & resummed & $x=2$ & $x=1$ & $f(0^+)$ \\
\midrule
$O(g_r^{6})$  & 1.6 & 5.1 & 0.094 & 0.25 & 0.36 & 15.50 \\
$O(g_r^{8})$  & 2.9 & 0.82 & 0.0098 & 0.031 & 0.044 & 15.94 \\
$O(g_r^{10})$ & 4.3 & 1.8 & 0.0015 & 0.0022 & 0.0010 & 16.01 \\
$O(g_r^{20})$ & 46 & 0.049 & $6.1\times10^{-5}$ & 0.0036 & 0.013 & 15.96 \\
$O(g_r^{40})$ & $1.9\times10^{4}$ & $4.6\times10^{-4}$ & $1.4\times10^{-6}$ & $5.6\times10^{-4}$ & 0.0050 & 15.96 \\
\bottomrule
\end{tabular}
\caption{Reconstruction of the transition line $f(x)=g_2^*/g_r$, $x=g_4/g_r^2$, below the convergence boundary $x_c=32/\pi\approx10.19$ from its weak-curvature coefficients through the given order. Errors are absolute, in units of $g_r$; the exact values are $f(5)=16.866$, $f(2)=16.347$, $f(1)=16.173$ and $f(0^+)=16$. ``Resummed'' denotes the conformal map (\ref{eq:resummed}); the Pad\'e approximants in $z$ are of order $[\lfloor n/2\rfloor/(n-\lfloor n/2\rfloor)]$.}
\label{tab:resummation}
\end{table}

\section{Finite-size effects and numerical validation}\label{sec:finiteN}

We test the planar solution against simulations in three ways that do not share the same finite-size systematics: extrapolated transition estimates test the phase boundary (Section~\ref{sec:tension}); direct comparison of histograms with the analytical density tests the planar shape; and matched finite-bin observables in the matrix and eigenvalue simulations check the finite-$N$ angular reduction and its sampling (Section~\ref{sec:hmcvalidation}). Section~\ref{sec:rosc} first gives the smooth finite-$N$ response to the oscillator curvature matrix used in the simulations.

\subsection{The finite-\texorpdfstring{$N$}{N} curvature matrix}\label{sec:rosc}
The curvature-only full-matrix simulations use the curvature matrix $\Rosc$ of \eqref{eq:Rosc}, which differs from the ladder by a uniform shift and a rank-one perturbation, both contributing at order $1/N$ to the smooth continuum response: the identity part shifts $g_2\to g_2+31g_r/2N$, and the rank-one part moves the top level from
$-16$ to $-8$ before the uniform shift. The exact rank-one angular factor $D(\Lambda)$ is derived in Appendix~\ref{app:rosc}, eq.~\eqref{eq:D}. At large $N$ the factor $D$ acts on each eigenvalue as an extra potential of order
$1/N$, which moves the centre of the S2 density and narrows its support. Together with the ladder's own $+\sigma_r/N$ and the
identity part $-31g_r/2N$ the zero of the smoothly continued continuum hard-edge coefficient moves to
\begin{equation}\label{eq:roscshift}
g_{2,N}^*=g_2^*+\frac{g_r}{N}\,\Delta_r+o(N^{-1}),\qquad
\Delta_r=-\frac{31}{2}-8\sqrt{\tanh\!\left(\frac{16g_r^2}{g_4}\right)}.
\end{equation}
Here $\Delta_r$ is the dimensionless smooth displacement coefficient ($\Delta_r\simeq-23.5$ at $g_4=2.5g_r^2$ and $5g_r^2$). This is the smooth continuum response at fixed couplings, rather than a finite-$N$ transition-estimator shift at criticality.

\subsection{Full-matrix HMC and transition extraction}\label{sec:tension}
The archived simulations evolve the original Hermitian matrix by hybrid Monte Carlo (HMC), with the kinetic term omitted. They do not use the angular reduction and so test it independently, but retain finite-size effects from the oscillator curvature and the sampling procedure. With $E_r=-g_r\Rosc-g_2\one$, the oscillator-curvature action and force (negative gradient in the trace inner product) are
\begin{equation}
 S_{\rm HMC}=N\tr(E_r\Phi^2+g_4\Phi^4),\qquad -\nabla S_{\rm HMC}=-N(E_r\Phi+\Phi E_r+4g_4\Phi^3).
\end{equation}
HMC uses Gaussian Hermitian momenta and a drift--kick--drift leapfrog with Metropolis correction; Table~\ref{tab:hmc-settings} summarises the C++ production runs.\footnote{For all sizes the integration step is calibrated automatically (initial value $0.05$, target acceptance $75\%$), with initially ten and at least five leapfrog steps. Prethermalisation uses $2^{12}$ steps with single-eigenvalue sign-flip proposals \cite{KovacikTekel2022} of probability $0.2$ (on CUDA when available), followed by $2^{10}$ thermalisation steps; the measurement interval is set by an autocorrelation estimate and capped at 32 trajectories. At $N=120$ only the quartic force matrix products are evaluated in single precision; the curvature force, field, momenta, Hamiltonian, Metropolis acceptance and measurements retain double precision, and thermalisation and calibration run on the CPU. This accelerated the leapfrog loop by up to a factor of ten relative to FP64 CUDA. For a recent extension of eigenvalue-update methods to cluster moves, see Ref.~\cite{KovacikHrmo2026}.}
\begin{table}[t]
\centering\small\begin{tabular}{lll}\toprule
 & $N=20,24,30,40,60$ & $N=120$ \\\midrule
Production backend & CPU & CUDA \\
Force precision & FP64 & FP32/FP64 \\
Retained configurations per replica & $2^{14}$ & $2^{12}$ \\
Replicas & 64 & 64 \\
Blocks per replica & 16 & 16 \\
$g_2/g_r$ range & $0$--$25$ & $10$--$25$ \\\bottomrule
\end{tabular}
\caption{Configured C++ HMC production settings for the transition scan. Both groups use $g_r=0.02$, $g_4/g_r^2=5,10,\ldots,50$ and unit spacing in $g_2/g_r$. FP32 and FP64 denote single and double precision, respectively.}\label{tab:hmc-settings}
\end{table}

\begin{figure}[!tp]
\centering\includegraphics[width=.91\textwidth]{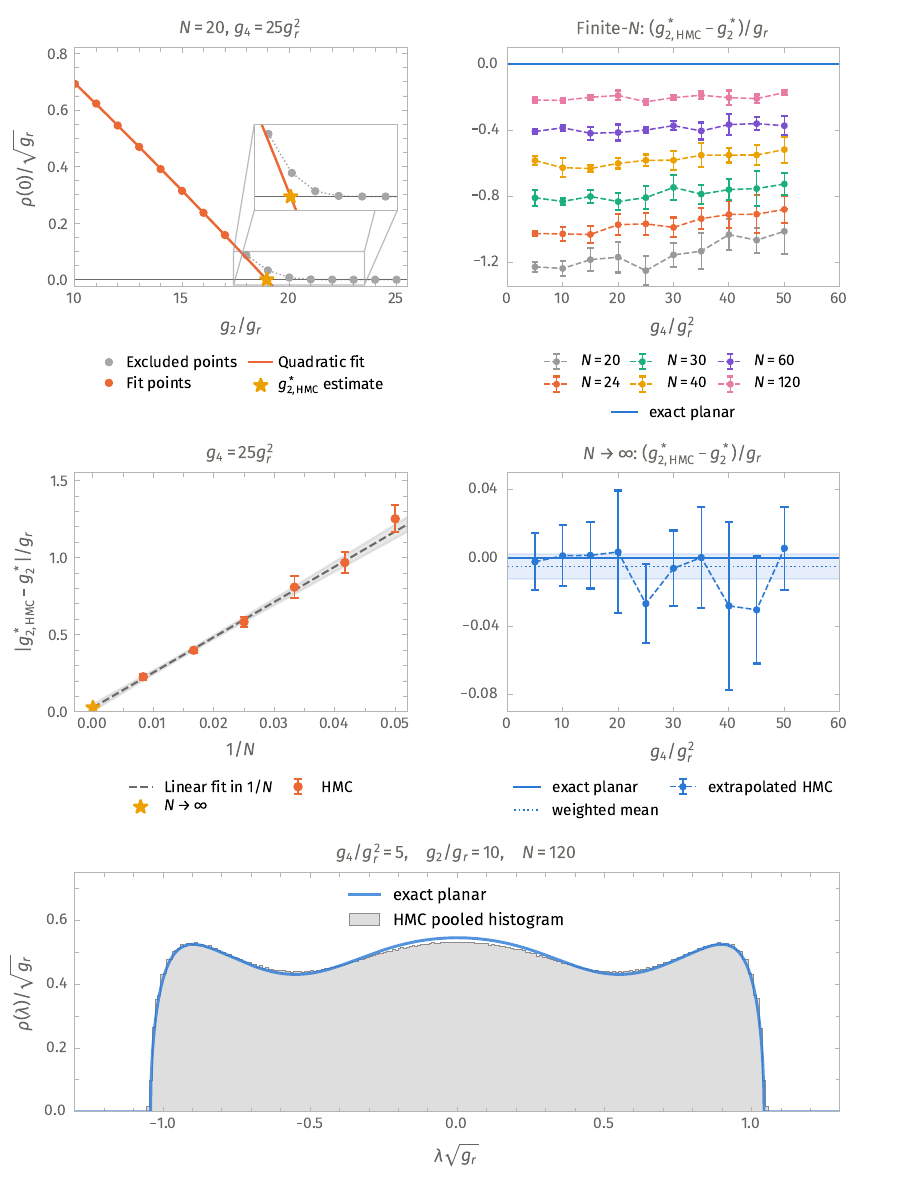}
\caption{Numerical validation of the planar solution. Top left: central density at $N=20$, $g_4=25g_r^2$, with the quadratic fit and its zero $g_{2,\mathrm{HMC}}^*$ (star); grey points and the inset show the excluded finite-$N$ tail. Top right: finite-$N$ residuals $(g_{2,\mathrm{HMC}}^*-g_2^*)/g_r$ for six sizes. Middle left: $1/N$ extrapolation at $g_4=25g_r^2$ (signed fit, absolute residuals shown) with the nominal 68\% band of the fitted mean. Middle right: extrapolated planar residuals, their weighted mean (dotted) and nominal standard error (band). Error bars are diagnostic. Bottom: pooled $N=120$ HMC histogram and exact planar density at $g_4=5g_r^2$, $g_2=10g_r$, without fitting or finite-size adjustment; independent histogram errors are unavailable.}\label{fig:hmc_low_g4}\label{fig:hmc_center_placeholder}\label{fig:hmc_hist_placeholder}
\end{figure}

The archived configurations also include a separate low-$g_4$ morphology scan, not used for the transition extrapolation. The transition scan comprises 1460 pooled histograms (512 bins, scaled interval $[-2,2]$) on the grids of Table~\ref{tab:hmc-settings}. The histograms use the scaled coordinate $\lambda/\lambda_+^{(0)}$, where the zero-curvature S1 endpoint (continued in $g_2$ if necessary) is
\begin{equation}
(\lambda_+^{(0)})^2=\frac{g_2+\sqrt{g_2^2+12g_4}}{3g_4}.
\end{equation}
 After undoing this scaling we fit the six central bins with an even quadratic to estimate $\rho(0)$. The transition estimate is the zero of a quadratic in $g_2$ fitted on the S1 side. Starting with six coupling points, the window grows until the next point exceeds the prediction by three combined diagnostic errors or the density drops below $2\%$ of its starting value. This criterion marks the onset of the rounded finite-$N$ tail (grey points and inset in Fig.~\ref{fig:hmc_center_placeholder}, top left), which is expected to shrink and vanish in the planar limit, so that the fit tracks the S1 branch.\footnote{We vary the starting points, anchored to the zero of a baseline fit beginning at $g_2/g_r=10$, and four error floors ($5\times10^{-5}$--$5\times10^{-4}$), retain roots within three grid spacings beyond the fit, and quote the median, combining in quadrature the regression errors, derived from pooled-bin residuals, and the window spread.} Neither the window selection nor the fits use the exact planar line, and the resulting uncertainties are diagnostic rather than calibrated confidence intervals. The sizes are equally spaced in the extrapolation variable, $1/N=k/120$ ($k=1,\ldots,6$), which samples the leading $1/N$ correction uniformly and places the planar limit one grid interval beyond the largest size.

The left-hand panels of Fig.~\ref{fig:hmc_low_g4} illustrate the procedure at $g_4=25g_r^2$: the $N=20$ window ensemble yields $18.955(88)$ and the planar extrapolation $20.181(24)$, in units of $g_r$, against $20.208$ exactly. The right-hand panels show the resulting operational transition estimates $g_{2,\mathrm{HMC}}^*$ at all couplings, as finite-size residuals and as independently extrapolated planar residuals; the median combined finite-$N$ uncertainty is $0.051g_r$. Independent weighted $1/N$ fits give, in units of $g_r$, RMS residual $0.016$ and weighted mean $-0.0049(74)$; the nominal $\chi^2/10=0.27$ (ten residuals, no parameters fitted to the exact curve) further quantifies this agreement. The extrapolated HMC transition line is in excellent agreement with the exact analytical prediction throughout the investigated range: the RMS relative discrepancy is $0.072\%$, and no individual deviation exceeds $0.14\%$. Agreement persists with quadratic extrapolation or removal of the last three $N=60$ points.

\subsection{Planar density and the reduced eigenvalue measure}\label{sec:hmcvalidation}
The bottom panel of Fig.~\ref{fig:hmc_hist_placeholder} compares a representative three-peak HMC eigenvalue distribution with the exact planar density. Without fitting parameters or finite-size adjustment, the agreement is excellent, for both the central peak and the peripheral condensate peaks.

The finite-$N$ angular reduction itself is checked by a separate comparison of independent Python full-matrix HMC and C Metropolis simulations of the reduced eigenvalue action \eqref{eq:Seff} with the exact oscillator correction \eqref{eq:D}, at 65 points with $N=20$, $26$, $34$, $42$, $50$ and $g_4=5g_r^2$.\footnote{Both use CPU double precision. The HMC runs use 500 thermalisation trajectories and 3000 or 5000 measurement trajectories in 40 blocks, with 40 leapfrog steps and thermalisation-stage step-size adaptation; the Metropolis runs use 5000 thermalisation sweeps and $10^5$ measurement sweeps in 50 blocks.} For bin half-width $\sigma_b$ we estimate the central density as $\langle\#\{i:|\lambda_i|<\sigma_b\}\rangle/(2\sigma_bN)$, the mean fraction of eigenvalues in the central bin divided by its width. At $\sigma_b\sqrt{g_r}=0.025,0.05,0.1$, the mean squared differences in units of the reported combined errors are $1.38,1.38,1.18$, respectively, with mean signed residuals below $0.07$ in magnitude. The matched observables share the same binning bias, and both simulations move by local updates, so the comparison does not test equilibration of the S2 sign populations; separate runs with sign-flip updates \cite{KovacikTekel2022} address that slow mixing. Taken together, the three comparisons provide independent numerical support for the exact finite-$N$ angular reduction and the planar solution, at the level of eigenvalue observables, density morphology and the phase boundary.

\subsection{Finite-window bias and reanalysis of the earlier simulations}\label{sec:windowbias}
The local Taylor coefficients need not agree with finite-window quadratic fits. Set $x=g_4/g_r^2$ and $k=t(g_2^*/g_r)/16$. Expanding the endpoint equation at small $x$ gives, for fixed $n\ge2$,
\begin{equation}\label{eq:window_hierarchy}
 a_n\sim\frac{(-1)^n e^{-w^*}k^{n-1}}{n!},\qquad k\sim64/x+\log2.
\end{equation}
The nonlinear expansion requires $|k\gamma|\ll1$ to resolve the quadratic coefficient; a uniform least-squares fit on $[-h,0]$ has leading relative bias $kh/2$. By contrast, in the pure-quartic limit $a_3=0$ and $a_4=-1/512$, so broad quadratic fits are much more effective.

\begin{figure}[!t]
\centering\includegraphics[width=\textwidth]{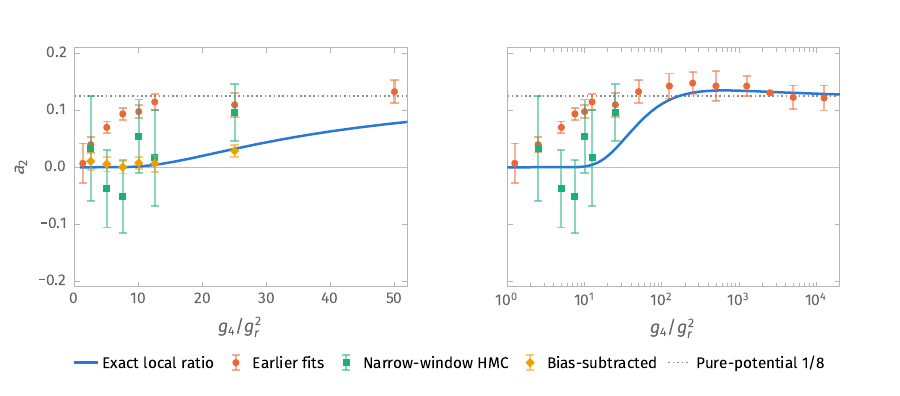}
\caption{Quadratic Taylor ratio $a_2$ (denoted $\#\gamma^2/\#\gamma$ in Ref.~\cite{PBT25}) on linear (left) and logarithmic (right) $g_4$ axes: exact local value (blue), earlier fits of Ref.~\cite{PBT25} (orange), narrow-window HMC fits with $0.40\le g_2/g_{2,\mathrm{ref}}(N)\le0.85$ and $g_{2,\mathrm{ref}}(N)=g_{2,N}^*$ from \eqref{eq:roscshift} (green), and the bias-subtracted diagnostic of Section~\ref{sec:windowbias} (gold, left only). Dotted: pure-potential value $1/8$. The reanalysis uses the six couplings with raw histograms; error bars are conditional standard errors.}\label{fig:gamma}
\end{figure}

To test this, we reanalysed the historical couplings $x=2.5,5,7.5,10,12.5,25$ of Ref.~\cite{PBT25} (80 of 82 size datasets with aligned metadata), matching the central-bin estimator, weights, coordinates and five-bin smoothing of the broad-window fits. At $x=10$, the extrapolated HMC coefficient $0.089(11)$ is close to the matched exact-density fit $0.083$, but both are far above the local coefficient $0.0015$. At $x=12.5$ the corresponding values are $0.103(15)$, $0.101$ and $0.0044$. Narrow-window fits ($0.40\le g_2/g_{2,\mathrm{ref}}(N)\le0.85$, using the reference mass from \eqref{eq:roscshift}, common sizes, parity-dependent slopes and a common intercept) agree within two conditional errors but cannot resolve the exponentially small ratios (Fig.~\ref{fig:gamma}). The bias-subtracted diagnostic (gold in Fig.~\ref{fig:gamma}),
\begin{equation}
a_2+a_{2,\mathrm{HMC}}^{\mathrm{fit}}-a_{2,\mathrm{planar}}^{\mathrm{fit}},
\end{equation}
is model-dependent; the uncertainties omit histogram correlations, window selection and finite-$N$ shape effects.

The finite-window bias persists in the planar limit, whereas the smooth oscillator response vanishes; the latter is negative at small $x$ and cannot explain the positive broad-window excess. The zero of the fitted density is less sensitive than its curvature, explaining why transition-line extraction remains reliable despite Taylor-ratio bias.

\section{Conclusions}\label{sec:conclusions}

Curvature alone reshapes the phase structure of the Grosse--Wulkenhaar model, even without the kinetic term. The exact angular reduction separates three effects: the mean curvature shifts the quadratic coupling, the spectral width generates a hyperbolic interaction between squared eigenvalues, and the arithmetic spectrum makes this interaction analytically tractable. In the planar limit the squared eigenvalues form a Chern--Simons-type gas with a hard wall, whose support either touches the wall (S1) or detaches from it (S2). For positive quartic coupling the equilibrium is unique and even, so there is no asymmetric equilibrium density and no first-order transition. The exact wall-pressure sum rule relates the central density to a thermodynamic moment and makes the transition across the line (\ref{eq:line-intro}) of third order everywhere, with a known amplitude, and the planar free energy is known in closed form up to the root of an elementary endpoint equation.

The separation of mean curvature and spectral width is directly visible in the phase diagram. As the positive quartic coupling vanishes, the last external quadratic level changes sign at the upper edge of the curvature spectrum, and the S1/S2 boundary approaches precisely that edge, $g_2^*(0^+)=16g_r$ for the truncated Heisenberg ladder; this is a limit of confining models rather than a critical point at $g_4=0$. The continued negative-quartic inner-well saddle instead terminates at the lower edge, with the $5/2$ planar free-energy singularity of pure two-dimensional gravity. Curvature thus separates critical endpoints that coincide in the pure quartic model, and their separation measures the spectral width. The upper endpoint supplies the spectral ingredient of the proposed link between phase structure and renormalisation \cite{Prekrat2021,PBT25}; renormalisability itself, and the full-model triple point, require the kinetic term. Between the two endpoints, where the quadratic form is indefinite, a central spectral core coexists with a peripheral condensate related to the occupied classical levels. Their competition, together with the Jacobian between squared and signed eigenvalues, produces at most four density maxima without additional cuts.

The exact solution also resolves the open observations of Ref.~\cite{PBT25}. The weak-curvature expansion of the transition line converges for $g_4/g_r^2\ge32/\pi$, so the turning points of successive truncations approach the convergence boundary rather than the physical endpoint. Their slopes nevertheless encode the exact tangent there, a method potentially applicable beyond this model at sufficiently high perturbative orders. A conformal resummation of the same coefficients reproduces the line below $32/\pi$, with an endpoint estimate of $15.5g_r$ already at $O(g_r^6)$ and within $0.4\%$ of $16g_r$ at the orders $O(g_r^8)$ and higher in Table~\ref{tab:resummation}. The multi-peak distributions at small $g_4$ belong to the one-cut phase and signal no phase transition, and the exact Taylor coefficients of the central density explain its near-linearity at small quartic coupling, while broad-window fits retain a substantial nonlinear bias. Independent full-matrix HMC simulations, which do not use the angular reduction, support the planar densities without fitting or finite-size adjustment, and their extrapolated transition points agree with the exact line within the diagnostic uncertainties.

Beyond the curvature model, we have solved the constrained Stieltjes--Wigert saddle of Ref.~\cite{SantilliTierz} at general finite 't~Hooft coupling, including its leading minimum-eigenvalue large-deviation rate, a direct application to the Chern--Simons side of the Langmann--Szabo--Zarembo correspondence.

Several questions remain open. The most important is the kinetic term itself. It is the only term of the action that depends on the relative signs of the eigenvalues, and hence the only one that can stabilise the uniformly ordered phase. Its natural place of action is the curvature-induced gap between the two critical lines: there the condensate is related to occupied classical curvature levels whose signs the curvature-only problem leaves free, while the kinetic term penalises opposite signs on neighbouring levels. We therefore expect the ordered phase to appear first in this gap at small $g_4$, and conjecture that the full-model triple point emerges from $(0,16g_r)$, consistent with earlier simulations \cite{Prekrat2021,PBT25}. The exact curvature measure is a controlled starting point for including the kinetic term, but not a straightforward one: $\tr(\Phi\mathcal K\Phi)$ depends on the angular variables through both factors of $\Phi$, so an exact expansion requires correlation functions of the HCIZ integral rather than the integral itself \cite{Morozov1992,Shatashvili1993,EynardPratsFerrer2006}. A simpler, approximate route is to add to the exact eigenvalue model the multitrace kinetic effective action obtained with the Haar measure, eq.~(4.28) of Ref.~\cite{PBT25}.

Second, the double-scaling limits. On the S1/S2 line the density vanishes quadratically at the origin, and on the continued gravity line it vanishes with a $3/2$ power at the soft edge, which suggests Painlev\'e~II and Painlev\'e~I limits, respectively \cite{BleherIts2003,BrezinKazakov1990,DouglasShenker1990,GrossMigdal1990}. The hyperbolic pair interaction is smooth at both critical points, so the local scaling functions should be the known ones, with the curvature entering through the relation between the scaling variables and the couplings; the planar exponents alone do not establish this.

Third, the gravity line reaches the origin of the coupling plane non-analytically (Section~\ref{sec:negative}), controlled by the infrared end of the curvature spectrum. The self-dual Grosse--Wulkenhaar model on the Moyal plane is a quartic Kontsevich model with an unbounded linear spectrum and a planar critical coupling at $-1/\log 4$ in the normalisation of Ref.~\cite{PanzerWulkenhaar2020}; whether the two are related as the curvature spectrum becomes unbounded is open.

Fourth, finite $N$. For even $N$, the partition function is a Pfaffian of moments (Section~\ref{sec:model}), so the thermodynamics at fixed unscaled couplings, which is what simulations measure, is accessible exactly. This includes the regular genus expansion, its crossover to resolved discrete curvature levels, and critical rounding, whose universal scaling function the available matrix sizes do not establish. Since the fixed-coupling planar density never develops additional cuts, the multi-cut-like histograms at very small $g_4$ call for a separate finite-$N$ and scaling analysis, to be presented in a companion paper.

Fifth, the exact solution offers a benchmark for positivity bootstraps, recently used to reconstruct eigenvalue distributions and select phases in multitrace models \cite{KovacikMagdolenova2025}. The curvature coupling introduces mixed traces with $R$, so the Dyson--Schwinger recursion no longer closes on the moments of $\Phi$ alone. Our exact densities, free energy and transition line test extensions to external-matrix models; bootstrapping the Grosse--Wulkenhaar model is ongoing work.

Finally, modified kinetic operators can have curvature-like effects on phase structure \cite{DolanOConnorPresnajder2002,OConnorSamann2007,SubjakovaTekel2020,Prekrat2021}; oscillator modifications can even generate explicit external-matrix couplings to the squared field \cite{Ydri2016}. For a non-equidistant external spectrum the exact factorisation is generally lost, but the evenness of a confining planar equilibrium persists. Extending the analysis would distinguish generic external-field effects from those specific to the arithmetic spectrum. The four-dimensional Grosse--Wulkenhaar model is a natural target for such an extension.

To return to the question posed at the outset: curvature alone fixes where the two-cut boundary ends, at the upper edge of the curvature spectrum rather than at its mean, and opens a gap of width $2\sigma_r$ between the two critical endpoints. It does not produce an ordered phase or a triple point. The curvature-only model is therefore an exact benchmark against which the contribution of the kinetic term can be measured.

\section*{Acknowledgements}
The work of JT was supported by VEGA 1/0604/26 grant \emph{Quantum structures of space-time}. The work of DP was funded by the Ministry of Science, Technological Development, and Innovation of the Republic of Serbia through two grant agreements with the University of Belgrade – Faculty of Pharmacy (Nos. 451-03-33/2026-03/200161 and 451-03-34/2026-03/200161).
DP also acknowledges support from COST Action CaLISTA (CA21109), supported by COST (European Cooperation in Science and Technology), under grant reference E-COST-GRANT-CA21109-feec1879.

\paragraph{Use of AI tools.}
The derivations, numerical checks, simulation and analysis code, and the
manuscript were developed with the assistance of ChatGPT (OpenAI) and
Claude (Anthropic), used interactively under the direction of the authors.
The authors checked the derivations and numerical results, compared them
with independent calculations of their own, and take full responsibility
for the content of the paper.

\section*{Data availability}
Numerical results, pooled histograms for the new scans, run configurations and analysis scripts are archived in \url{https://github.com/prexyz/GW-Phase-Data} (release \href{https://github.com/prexyz/GW-Phase-Data/releases/tag/data-v2}{\texttt{data-v2}}; data CC BY 4.0, scripts MIT). Production trajectories and simulation codes are not included.

\appendix
\begingroup
\setlength{\abovedisplayskip}{6pt plus 2pt minus 2pt}
\setlength{\belowdisplayskip}{6pt plus 2pt minus 2pt}
\setlength{\belowdisplayshortskip}{4pt plus 2pt minus 1pt}
\section{The angular integral for the unmodified curvature matrix}\label{app:rosc}

With $u_j=2\sigma_r\lambda_j^2$, the exact ratio for the displaced level is
\begin{equation}\label{eq:D}
\frac{\int \dd{U}\,e^{g_rN\tr(U^\dagger(R+8P_N)U\Lambda^2)}}{\int \dd{U}\,e^{g_rN\tr(U^\dagger RU\Lambda^2)}}=\frac{\Gamma(N)}{\Gamma(N/2)^2}D(\Lambda),
\qquad D(\Lambda)=\int_0^\infty\frac{y^{N/2-1}\dd{y}}{\prod_j(y+e^{-u_j})}.
\end{equation}
Here $\Gamma$ denotes the Euler gamma function. For a general displacement $r_N\to r_N-2\sigma_r\alpha/N$, set $x_j=e^{-u_j}$. In the HCIZ determinant, after removing one factor $x_j$ from each column, the last row changes from $x_j^{N-1}$ to $x_j^{N-1-\alpha}$. Its determinant ratio is the divided difference of $x^{N-1-\alpha}$; the spectral Vandermonde ratio cancels its derivative prefactor $\prod_{k=1}^{N-1}(k-\alpha)/(N-1)!$. The simplex representation of the divided difference therefore gives the normalised angular ratio $\mathbb E[(\sum_j p_j x_j)^{-\alpha}]$, where $\mathbb E$ is expectation for the vector $(p_1,\ldots,p_N)$ uniform on the simplex $\sum_j p_j=1$, $p_j\geq0$. Continuity includes integer $\alpha$ and coincident levels. For $0<\alpha<N$, integrating the identity
\begin{equation}
\prod_j(y+x_j)^{-1}=\mathbb E\biggl[\Bigl(y+\sum_j p_jx_j\Bigr)^{-N}\biggr]
\end{equation}
against $y^{N-\alpha-1}\dd y$ gives the same expectation multiplied by $B(N-\alpha,\alpha)$, the beta function. Taking $\alpha=N/2$ proves \eqref{eq:D}, including the even-$N$ confluent case.

At large $N$, the asymptotic form is
\begin{equation}
\log D=N\max_y\psi(y)+O(\log N),\qquad \psi(y)=\frac12\log y-\int\rhosq(u)\log(y+e^{-u})\dd{u}.
\end{equation}
 The maximum
$y_s$ satisfies $\int\rhosq(u)\dd{u}/(1+e^{-u}/y_s)=\frac12$, so for a density symmetric about $u_0$, such as that of S2,
$y_s=e^{-u_0}$, by the identity $1/(1+e^{-\eta})+1/(1+e^\eta)=1$ for offsets $\eta$ from the centre. Since $\psi$ is stationary at $y_s$, the factor $D$ acts on each
eigenvalue as the extra potential $\frac1N\log(y_s+e^{-u})$ in the one-body potential of the eigenvalue action, and the saddle-point
equation \eqref{eq:saddle} becomes
\begin{equation}
\frac{u-u_0}{t}-\frac2N\,\frac{1}{1+y_se^u}=\PV\int \dd{u'}\,\rhosq(u')\coth\frac{u-u'}{2}.
\end{equation}
For S2 the constant term moves the centre by $t/N$ and the odd part gives $f_{\rm S2}(\eta)=\eta/t+N^{-1}\tanh(\eta/2)$ in place of $\eta/t$, where $\eta$ is measured from the shifted centre. The two soft-edge conditions of the Cauchy resolvent reduce, by the oddness of $f_{\rm S2}$, to
\begin{equation}
\frac1\pi\int_0^\pi f_{\rm S2}(\log y)\dd{\theta}=1,
\qquad y=\cosh w-\sinh w\cos\theta.
\end{equation}
Indeed, for $y^{-1}=\cosh w-\sinh w\cos\varphi$ one has $|\dd\varphi|=\dd\theta/y$, so the second condition is the negative of the first. With the uniform angular average $\langle\cdot\rangle_\theta=\pi^{-1}\int_0^\pi(\cdot)\dd\theta$, the identities $\langle\log y\rangle_\theta=2\log\cosh(w/2)$ and $\langle2/(1+y)\rangle_\theta=1/\cosh(w/2)$ give
\begin{equation}
\frac2t\log\cosh\frac w2+\frac1N\left(1-\frac1{\cosh(w/2)}\right)=1.
\end{equation}
Thus the shift of the half-width is $\delta w=-t\tanh(w/4)/N$. The centre and width shifts, together with the ladder and identity shifts, give \eqref{eq:roscshift}.

\section{Critical free-energy amplitude}\label{app:critical-amplitude}
Set $x=\tanh(u_+/4)$ and write the endpoint equation \eqref{eq:planar-endpoint-z} as
\begin{equation}
\gamma_r=\mathcal E=\frac{1+x}{x}+\frac{1}{t}\left[\frac{1+x}{x}\log(1-x^2)-2\log(1+x)\right].
\end{equation}
At the fold $x=x^*$, $t^*=\sigma_r^2/g_4^*=-\mathcal D$ and $\mathcal E_x=0$, where $\mathcal D=\mathcal D(x^*)$ is the function defined in Section~\ref{sec:negative}.
With subscripts $x$ denoting derivatives at fixed $t$ and $w_e=1+\log(1-x^2)/t$, direct differentiation gives
\begin{equation}
\mathcal E_x=-\frac{w_e}{x^2}-\frac{4}{t(1-x^2)},\quad
\left.\mathcal E_{xx}\right|_*=-\frac{2(3+(x^*)^2)}{t^*x^*(1-(x^*)^2)^2}>0,\quad
\frac{\dd}{\dd x}(w_e^2/x)=w_e\mathcal E_x.
\end{equation}
At fixed negative $t$, put $\delta\gamma_r=\gamma_r-\gamma_r^*(t)$, where $\gamma_r^*(t)$ is the value at the fold. On the smaller-$x$ branch,
\begin{equation}
x-x^*(t)=-\sqrt{\frac{2\delta\gamma_r}{\left.\mathcal E_{xx}\right|_*}}+O(\delta\gamma_r),
\end{equation}
with fold quantities evaluated at that $t$.
Since $\partial_{\gamma_r}(w_e^2/x)=w_e$, integration gives
\begin{equation}
w_e^2/x=(w_e^2/x)_*+w_e^*\delta\gamma_r-\frac23(w_e')^*\sqrt{2/\mathcal E_{xx}|_*}\,\delta\gamma_r^{3/2}+O(\delta\gamma_r^2).
\end{equation}
Here a star denotes evaluation at the fold, and $(w_e')^*=\partial_x w_e|_*$. Integrating once more, using
\begin{equation}
\frac{2}{t}\partial_{\gamma_r}F=1-\gamma_r+\frac{w_e^2}{x},
\end{equation}
yields the $5/2$ singularity in $\delta\gamma_r$ with coefficient
\begin{equation}
-\frac{2t(w_e')^*}{15}\sqrt{\frac{2}{\left.\mathcal E_{xx}\right|_*}}.
\end{equation}
At fixed $\gamma_r$, define $I_1=-\log(1-x^*)-\frac{1-x^*}{1+x^*}\log(1+x^*)$ and use
\begin{equation}
\delta\gamma_r=\frac{(1+x^*)I_1}{\sigma_r^2 x^*}(g_4-g_4^*)+O((g_4-g_4^*)^2),
\qquad (w_e')^*=-\frac{2x^*}{t^*(1-(x^*)^2)}.
\end{equation}
Consequently the amplitude in \eqref{eq:Fsing} simplifies to
\begin{equation}\label{eq:amplitude}
\mathcal A_F=\frac{4(1+x^*)^{5/2}}{15\sigma_r^5 x^*}\sqrt{\frac{\mathcal D}{3+(x^*)^2}}\,I_1^{5/2}.
\end{equation}
At fixed $g_2-\mu_r=-1$ the pure-quartic limit is $384\sqrt3/5$.

\section{Barrier height near the gravity line}\label{app:barrier}
Expanding the exterior force of Section~\ref{sec:critical} at the soft edge gives
\begin{equation}
 f_{\rm ext}=-\frac{\epsilon_+}{2}\Wexp+b\,\Wexp^3+O(\Wexp^5),\qquad
 b=-\frac{1-\Uexp_+^{-3/2}}{3t}>0 .
\end{equation}
Since $u-u_+=(1-\Uexp_+^{-1})\Wexp^2+O(\Wexp^4)$, the barrier maximum lies at $\Wexp_{\rm b}^2=\epsilon_+/(2b)+O(\epsilon_+^2)$. Integrating the force gives, to leading order,
\begin{equation}
 \Delta V_{\rm eff}=\frac{2(1-\Uexp_+^{-1})}{15(2b)^{3/2}}\,\epsilon_+^{5/2}+O(\epsilon_+^{7/2}).
\end{equation}
At the nondegenerate fold, $\epsilon_+\propto(g_4-g_4^*)^{1/2}$ along the admissible branch at fixed $g_2<r_{\min}$, so the barrier vanishes as $(g_4-g_4^*)^{5/4}$. This is a single-eigenvalue barrier, not a lifetime estimate.

\section{Density morphology and peak-count bounds}\label{app:peaks}
In S2, on the positive cut, by \eqref{eq:s2},
\begin{equation}\label{eq:rho-s2-log-concavity}
\rho(\lambda)=\frac{\sqrt{2\sigma_r u}}{\pi t}\arccos\mathpzc{V},\qquad
\mathpzc{V}=e^{-t/2}\cosh\frac{u-u_0}{2}.
\end{equation}
Since $0<\mathpzc{V}<1$ and $\mathpzc{V}''=\mathpzc{V}/4>0$, we have $(\arccos\mathpzc{V})''<0$, so $\rho$ as a function of $u$ is strictly log-concave. It vanishes at both endpoints, giving one maximum per cut, including the limiting critical density.

In S1, both the appearance and the annihilation of noncentral maxima are folds of the exact density. Write $c=t\epsilon_-/2$ and define
\begin{equation}
 \mathpzc{A}=\sqrt{\frac{1-e^{u-u_+}}{e^u-1}},\qquad
 \mathpzc{B}=\arccos\frac{\cosh\frac{u-u_+/2}{2}}{\cosh\frac{u_+}4},\qquad
 \mathpzc{C}(u,u_+)=-\frac{\mathpzc{B}+2u\mathpzc{B}_u}{\mathpzc{A}+2u\mathpzc{A}_u} .
\end{equation}
Since $\rho\propto\sqrt u(c\mathpzc{A}+\mathpzc{B})$ by \eqref{eq:s1}, a noncentral stationary point obeys $c=\mathpzc{C}(u,u_+)$ and a stationary inflection obeys $\mathpzc{C}_u=0$; subscripts $u$ denote derivatives at fixed $u_+$. The denominator cannot vanish in $0<u<u_+$, since
\begin{equation}
 \frac{\mathpzc{A}+2u\mathpzc{A}_u}{\mathpzc{A}}=1-\frac{u}{e^{u_+-u}-1}-\frac{u}{1-e^{-u}}<0.
\end{equation}
Moreover $\sqrt u\,\mathpzc{B}$ is strictly log-concave by the same argument as in S2, and vanishes at both endpoints. Its unique maximum therefore bounds the possible positive stationary points of the S1 density from above: for $c>0$, the equation $c=\mathpzc{C}$ can hold only where $\mathpzc{B}+2u\mathpzc{B}_u>0$. Thus both numerically identified fold branches are given by a single scalar equation at fixed $u_+$. Their parametric map in ladder units follows from \eqref{eq:norm}:
\begin{equation}
\begin{aligned}
 \frac{g_4}{g_r^2}&=\frac{64}{\mathpzc{C}(1-e^{-u_+/2})+2\log\cosh\frac{u_+}4},\\
 \frac{g_2}{g_r}&=16-\frac{g_4}{4g_r^2}\left(\mathpzc{C}-\log\frac{2}{1+e^{-u_+/2}}\right).
\end{aligned}
\end{equation}
The folds satisfy $\mathpzc{C}_u=0$, and the cusp satisfies $\mathpzc{C}_u=\mathpzc{C}_{uu}=0$. Figure~\ref{fig:phase} shows the two numerically tracked branches; their global topology remains open.

\paragraph{Global peak-count bound.} For $c>0$ in S1, set $f=\sqrt u(c\mathpzc{A}+\mathpzc{B})$ and $h=2\sqrt u\,f_u$. Differentiation gives
\begin{equation}\label{eq:peak-exp-poly}
 h_u=\frac{\mathpzc{P}(\Uexp)}{2\sqrt{\Uexp_+}(\Uexp-1)^{5/2}(\Uexp_+-\Uexp)^{3/2}},
\end{equation}
where $\mathpzc{P}(\Uexp)$ is a nonzero exponential polynomial in $u$, belonging to the eight-dimensional span of
\begin{equation}\label{eq:peak-polynomial-basis}
1,\quad \Uexp,\quad \Uexp\log\Uexp,\quad \Uexp^2,\quad \Uexp^2\log\Uexp,\quad \Uexp^3,\quad \Uexp^3\log\Uexp,\quad \Uexp^4.
\end{equation}
Repeated use of Rolle's theorem after dividing by the lowest exponential bounds its real zeros in $u$ (positive zeros in $\Uexp$) by seven, counted with multiplicity.
Analyticity of $f$ at $u=0$ forces a double zero of $\mathpzc{P}$ at $\Uexp=1$; $\mathpzc{P}(\Uexp_+)<0$ and $\mathpzc{P}(+\infty)>0$ force a zero above $u_+$. If $f_u(0)>0$, $\mathpzc{P}$ starts positive and ends negative on the support, leaving at most three interior zeros (odd multiplicity total). If $f_u(0)<0$, $\mathpzc{P}$ is negative on both sides of $\Uexp=1$, but positive as $\Uexp\to0^+$, forcing another exterior zero; the even interior count is at most two. At $f_u(0)=0$ one obtains explicitly
\begin{equation}\label{eq:flat-central-max}
 f(u)=f(0)-\frac{(\Uexp_++4\sqrt{\Uexp_+}+1)^2}{24(\sqrt{\Uexp_+}+1)(\Uexp_++1)\sqrt{\Uexp_+-1}}u^2+O(u^3).
\end{equation}
The origin is a strict quartically flat maximum; the zero of $\mathpzc{P}$ at $\Uexp=1$ is then triple and again at most two interior zeros remain. Since $h(0)=0$, Rolle's theorem bounds the interior zeros of $h$ by those of $h_u$. A central maximum with two positive maxima would require at least four stationary points, while a central minimum with three positive maxima would require at least five. Reflection proves the bound, including degenerate stationary points: at most three maxima if the origin is a maximum, and at most four if it is a minimum. These bounds concern fixed-coupling planar equilibrium; the global topology of the fold curves is a separate question.

\par\vfill
\section*{Notation}\label{sup:background}
\phantomsection
\addcontentsline{toc}{section}{Notation}
\begingroup
\small
\setlength{\tabcolsep}{4pt}
\renewcommand{\arraystretch}{1.00}
\noindent\begin{tabular}{@{}p{.245\linewidth}p{.705\linewidth}@{}}
\toprule
Symbol & Meaning \\
\midrule
$g_2,g_4,g_r$ & Quadratic, quartic and curvature couplings in the planar scaling \\
$r_i,r_{\min},r_{\max}$ & Eigenvalues of $-g_rR$ and their limiting spectral edges \\
$\mu_r,\sigma_r$ & Planar spectral mean and half-width (not standard deviation) \\
$\lambda,\rho(\lambda)$ & Signed eigenvalue and its normalised planar density \\
$u,\rhosq(u)$ & Squared coordinate $u=2\sigma_r\lambda^2$ and its density \\
$t$ & Chern--Simons and Stieltjes--Wigert 't Hooft coupling $\sigma_r^2/g_4$ \\
$\Uexp$ & Exponential of the $u$ variables: $\Uexp=e^u$, $\Uexp_0=e^{u_0}$, $\Uexp_\pm=e^{u_\pm}$ \\
$\Wexp$ & Auxiliary variable $\sqrt{|\Uexp_+-\Uexp|/(\Uexp-1)}$ \\
$u_0$ & Unconstrained Chern--Simons centre $\sigma_r(g_2-\mu_r)/g_4$ \\
$\lambda_\pm,u_\pm,w$ & Inner/outer edges in $\lambda\ge0$ and $u$ \eqref{eq:endpoint_map}; $w=(u_+-u_-)/2$ \\
$\gamma_r$ & Curvature-edge distance $(r_{\max}-g_2)/\sigma_r$ \\
$\epsilon_-,\epsilon_+$ & S1 hard- and soft-edge coefficients \\
$w_e$ & Weight of the hard-edge term \\
$V_{\rm eff},\widetilde V_{\rm eff}$ & Single-eigenvalue potential in $\lambda$ and twice its value in $u$ \\
$F_N,F,m_k$ & Normalised free energy, its planar limit and planar eigenvalue moment \\
$g_2^*,g_4^*,\gamma$ & Critical couplings and relative distance $\gamma=(g_2-g_2^*)/g_2^*$ \\
$a_1,a_{n\ge2}$ & Central-density linear amplitude and relative Taylor coefficients \\
\bottomrule
\end{tabular}
\endgroup

\vspace{7pt}

All logarithms are natural. Primes on coordinates distinguish eigenvalues; on functions they denote derivatives unless stated otherwise. Symbols used only within one subsection, constants $a,b,c$ and auxiliary variables $x,y$ are defined locally. The Stieltjes--Wigert wall $z$ is unrelated to the series variable $z$ of Section~\ref{sec:series}, and the conformal variable $\zeta$ there to the resolvent argument $\zeta$ of Section~\ref{app:resolvent}.

\endgroup
\clearpage

\ifdefined\GWPreview
\bibliographystyle{unsrt}
\else
\bibliographystyle{JHEP}
\fi
\bibliography{references}
\end{document}